\documentclass[conference,a4paper]{IEEEtran}
\IEEEoverridecommandlockouts
\usepackage{color}   
\usepackage[linktocpage=true,hidelinks]{hyperref}
\hypersetup{
	colorlinks=false,
	citebordercolor	={0 0 1},
}

\usepackage{cite}
\DeclareMathAlphabet\mathbfcal{OMS}{cmsy}{b}{n}

\usepackage{graphicx,epstopdf}

\usepackage{bbm}
\usepackage{amssymb}
\usepackage{amssymb,amsthm}
\usepackage{color}
\usepackage{amsfonts}
\usepackage{verbatim}
\usepackage{epstopdf}
\usepackage{cite}
\usepackage{tabulary,float}
\usepackage{mathtools}
\usepackage{enumitem}
\usepackage{dsfont}
\usepackage{graphicx}
\usepackage{subcaption}
\usepackage{multirow}
\usepackage{ragged2e}

\newcommand{\isdefinedas}{\stackrel{\Delta}{=}}

\def\home{\hbox{\kern3pt \vbox to13pt{}%
   \pdfliteral{q 0 0 m 0 5 l 5 10 l 10 5 l 10 0 l 7 0 l 7 5 l 3 5 l 3 0 l f
               1 j 1 J -2 5 m 5 12 l 12 5 l S Q }%
   \kern 13pt}}

\usepackage{chngcntr}
\usepackage{apptools}

\newtheorem{theorem}{Theorem}
\newtheorem*{theorem*}{Theorem}
\newtheorem{lemma}{Lemma}

\newtheorem{corollary}{Corollary}
\newtheorem{remark}{Remark}

\usepackage[font=small]{caption}

\newtheorem{lem}{Lemma}[section]
\newtheorem{thm}{Theorem}[section]

\newtheorem{defn}{Definition}

\newcommand{\newexample}[1]{%
\theoremstyle{exmp} 
\newtheorem{example#1}{Example}%
\expandafter\renewcommand\csname theexample#1\endcsname{#1(\alph{example#1})}%
}

\newexample{1}
\newexample{2}

\newcommand{\hilbert}{\mathcal{H}}

\newcommand{\Red}{\color{red}}

\newcommand{\lr}[1]{\left(#1\right)}

\newcommand{\Ls}{\Lambda_{\sigma}}
\newcommand{\Lr}{\Lambda_{\rho}}
\newcommand{\tr}{\mathrm{Tr}}
\newcommand{\ds}{\displaystyle }
\newcommand{\proj}{\mathrm{P}}
\newcommand{\cp}{\mathcal{P}}
\newcommand{\cs}{\mathcal{S}}
\newcommand{\Tau}{\mathrm{T}}

\newcommand{\I}{\mathrm{I}}

\AtAppendix{\counterwithin{theorem}{section}}
\AtAppendix{\counterwithin{lemma}{section}}

\usepackage{pifont}

\usepackage[utf8]{inputenc} 
\usepackage[T1]{fontenc}
\usepackage{url}              
\usepackage{cite}             
\usepackage{multirow}
\usepackage{wrapfig}
\usepackage{xcolor}
\usepackage{tikz}
\usetikzlibrary{arrows.meta, positioning}

\usepackage{mleftright}       
\mleftright                   

\usepackage{graphicx}         
\usepackage{epstopdf}

\usepackage{booktabs}         

\allowdisplaybreaks
\begin{document}

\title{Error Minimizing Measurements and Maximum Acceptance in Asymmetric Postselected Discrimination between Two Quantum States} 
\author{%
	\IEEEauthorblockN{Saurabh Kumar Gupta, Abhishek K. Gupta}
	\thanks{Saurabh Kumar Gupta and Abhishek K. Gupta are with IIT Kanpur, India, 208016. Email: saurabhg20@iitk.ac.in, gkrabhi@iitk.ac.in. A part of this work was presented at ISIT 2023 \cite{gupta2023characterizing}.}
}

\maketitle

\begin{abstract}
In hypothesis testing for discriminating between two quantum states, a measurement is performed to determine the state of a quantum object that can be in one of the two possible states. In postselected hypothesis testing, a third outcome is added, corresponding to rejecting the test. In the postselected scenario, the minimum error conditioned on observing one of the selected outcomes in one-shot asymmetric hypothesis testing has been characterized in the literature. For such a discrimination problem, we obtain the set of all measurements that achieve the minimum error. We have given an arbitrary error-minimizing measurement in a parametric form. We further characterize state-wise acceptance, defined as the probability of obtaining one of the selected (or accepted) outcomes, for an arbitrary error-minimizing measurement in terms of error-minimizing measurement parameters. Over the set of measurements that achieve the minimum error, we have maximized acceptance, and given an example that achieves the maximum acceptance, thus providing one of the best measurements in terms of acceptance. While obtaining the results, we have also discussed comparisons with symmetric testing and unambiguous state discrimination (USD), thereby completing the acceptance characterization for one-shot cases.
\end{abstract}

\textit{Index Terms-} quantum state discrimination, hypothesis testing, measurement operator, type-1 and type-2 error

\section{Introduction}

\begin{figure}[b]
	\vspace*{-5mm}
	\begin{center}
		\includegraphics[scale=0.5]{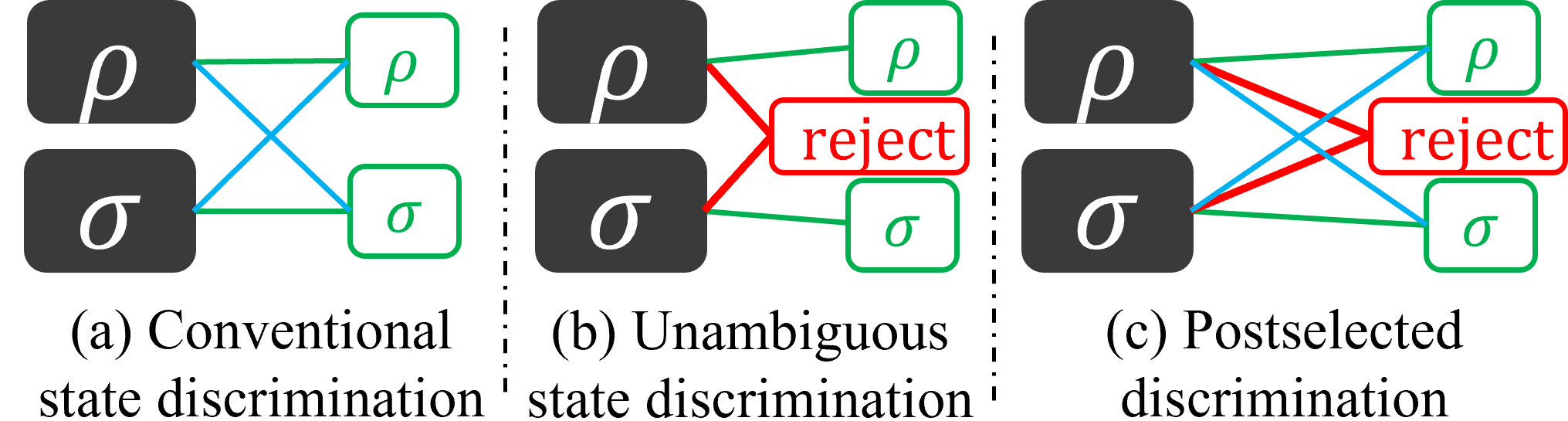}
	\end{center}	
	\caption{Illustration showing three types of state discrimination. In all the three subfigures, the black boxes on the left represent an unknown object in the state $\rho$ or $\sigma$. Colored boxes on the right show possible outcomes. Among these, the green boxes correspond to the accepted outcome, and the red boxes correspond to the rejected outcome. Among the connecting lines, green represents a correct decision, blue represents an incorrect decision, and red represents rejection of the test. It is clear from (b) that, in USD, outcomes corresponding to blue lines are not allowed.}
	\label{fig: diff}
\end{figure}

	With the emergence of quantum cryptography, the use of quantum properties of nature for storing and communicating information has gained attention in the research community \cite{nielsen2001quantum}. Quantum state discrimination is among the fundamental requirements for recovering stored or communicated information \cite{watrous2018theory,hayashi2016quantum,wilde2013quantum}. It aims to identify an unknown state of a quantum object that can take two values by performing a two-outcome quantum measurement, with each outcome corresponding to declaring the object to be in one of the states. Such a measurement can distinguish two orthogonal states accurately, but it cannot discriminate between two non-orthogonal states. As we know that measurement results are probabilistic, identification errors can occur (see Fig. \ref{fig: diff} (a)). If an object is in the first state but declared to be in the second state, this is called a type-1 error. Similarly, if the object is falsely declared to be in the first state, this is called a type-2 error. Hence, the performance of a measurement can be characterized by these two error probabilities.

	While desirable, it is usually not possible to make both error probabilities vanish. Measurements that lower one kind of error increase the other, and vice versa, so a trade-off is sought. For example, asymmetric hypothesis testing fixes a maximum value for the type-1 error and then aims to minimize the type-2 error. In symmetric hypothesis testing, a linear combination of the two error probabilities, weighted by the prior probabilities of the two states, is minimized. In one-shot asymmetric testing, the minimum error is known in terms of hypothesis testing relative entropy \cite{datta2013smooth}. In one-shot symmetric testing, the minimum error is characterized by the Helstrom-Holevo theorem \cite{helstrom1969quantum,holevo1972analogue} in terms of trace norm. In asymptotic testing, when a large number of copies of the quantum object are available, the minimum error vanishes exponentially with the number of copies of the unknown state \cite{ogawa2005strong,nussbaum2009chernoff}. 


While conventional quantum state discrimination fails to distinguish non-orthogonal states without an error, it is possible to do so with full confidence if we allow measurements with an additional outcome corresponding to declaring "test failure" where no declaration is made. Such discrimination strategies are collectively known as `unambiguous state discrimination' (USD). USD is designed in a way that the decision whenever taken is always correct otherwise a failure in the testing is declared and no decision is made (see Fig. \ref{fig: diff} (b)). Further, the measurement can be designed such that the probability of test failure is minimum \cite{ivanovic1987differentiate,peres1988differentiate,feng2004unambiguous}.  
There are also results on generalizing USD to non-zero error cases in symmetric hypothesis testing, with several performance metrics studied \cite{fiuravsek2003optimal,croke2006maximum,herzog2009discrimination,bagan2012optimal}. More generalizations interpolate between USD and conventional discrimination, yielding both as special cases \cite{chefles1998strategies,chefles1998quantum,zhuang2020ultimate}. A comprehensive survey of various quantum state discrimination strategies is given in \cite{barnett2009quantum,bae2015quantum}.

USD of states is feasible only when they do not have the same support. Here, the support of a state is the subspace spanned by its density operator's eigenvectors corresponding to non-zero eigenvalues. When states have the same support, even with a third outcome for declaring the test inconclusive, the errors cannot be reduced to zero, so USD is not feasible \cite[Theorem 2]{feng2004unambiguous}. In such cases, postselected discrimination (PSD) generalizes USD by allowing errors while keeping the system model unchanged (see Fig. \ref{fig: diff}(c)). Thus, USD is a special case of PSD in which errors must be zero. Similar to USD, PSD also has three outcomes. A decision is made only when the first two outcomes are observed, which corresponds to selecting or accepting a test outcome; hence, the testing is termed postselected discrimination \cite{regula2022postselected} (see Fig. \ref{fig: diff}). Further, the test is declared inconclusive when the third outcome is observed. Postselected error probabilities are defined conditional on the accepting outcomes. As expected, postselected asymmetric hypothesis testing aims to minimize postselected type-2 error while ensuring that the postselected type-1 error is below a certain threshold. Postselected symmetric hypothesis testing aims to minimize the postselected symmetric error, defined as the conditional average of type-1 and type-2 errors given that one of the accepted outcomes is observed \cite{regula2022postselected}.

The measurements that minimize error in PSD may still have a high probability of `a test failure' (i.e., getting the third outcome), which may render the test unusable. For better usability of the test, this probability should also be small. To characterize usability, in our preliminary work \cite{gupta2023characterizing}, we defined a performance metric, \textit{acceptance}, as the probability of accepting the test outcomes, i.e., the probability of `not declaring a test failure'. We stated a necessary and sufficient condition for an arbitrary measurement to be error-minimizing and obtained the maximum acceptance as an optimization expression, with analysis limited to a pair of states with the same support. In \cite{gupta2024error}, for symmetric hypothesis testing, the error-minimizing measurements were obtained and analyzed separately for states with the same and different supports. This work provides the set of all error-minimizing measurements, simplified forms of maximum acceptance for these measurements, and an example that achieves the maximum acceptance. Symmetric hypothesis testing suffers from a critical problem that it requires the prior probabilities of the two states which may not be known. In such case, asymmetric hypothesis testing is applied which treats the two errors separately without combining them into a single error. 

Asymmetric hypothesis testing is particularly important in critical event detection systems, where a high error probability in detecting a single event carries a high cost. Examples include: (1) a safety-critical control system, where a false command could be catastrophic; (2) a medical communication system, where missing a critical alarm may be worse than generating a false alarm; and (3) a wireless system, where one decoding error may cause much more retransmission cost than another. In quantum channels, asymmetric hypothesis testing has many applications, including (1) quantum sensing and (2) finding exponents for classical-quantum channel coding. In these problems, measurement design and detection are constrained by an upper bound on type-1 error probability. Under this constraint, minimizing type-2 error yields the best measurement. This leads to asymmetric hypothesis testing. Unlike symmetric testing, which requires prior probabilities, asymmetric hypothesis testing does not require them and treats the two errors separately rather than combining them into a single error. None of the prior work has studied acceptance for asymmetric PSD, which is the goal of this paper.

\textbf{Contributions: }In this work, we investigate the asymmetric postselected discrimination of the two states which may or may not have equal support. In particular, the work has the following contributions:

\begin{enumerate}[wide,labelindent=0pt, leftmargin=0pt, listparindent=0pt]
	\item \textbf{Characterization of error minimizing measurements:} For asymmetric postselected discrimination, we find the set of all measurements that minimize the postselected asymmetric error. We simplify the measurement constraints required to achieve the minimum error so that each error-minimizing measurement can be expressed in a simple parameterized form. We provide a method to construct any error-minimizing measurement in terms of these parameters. 
	
	\item \textbf{Maximum achievable acceptance for an error minimizing measurement:} For each measurement, we derive a simple expression for acceptance and then maximize acceptance over the set of all error minimizing measurements. We obtain a closed-form expression for the maximum acceptance in some cases and discuss properties and bounds in the remaining cases. We also compare our results with those for the symmetric case and USD. To the best of our knowledge, most prior work in the literature \cite{ivanovic1987differentiate,peres1988differentiate,feng2004unambiguous,rudolph2003unambiguous,chefles1998unambiguous,stojnic2007unambiguous,fiuravsek2003optimal,croke2006maximum,herzog2009discrimination,bagan2012optimal} is related to the USD of a set of $n$ states or a generalization related to the symmetric case. Hence, our contributions are novel with regard to the existing literature.

\begin{table}[b]
	\vspace*{-3mm}
	\centering
	\scalebox{0.95}{
		\begin{tabular}{||>{\centering\arraybackslash}p{0.128\linewidth}||>{\RaggedRight\arraybackslash}p{0.35\linewidth}|>{\RaggedRight\arraybackslash}p{0.35\linewidth}||}
			\hline \hline
			Discrimin-ation type &If support is equal &If support is not equal\\
			\hline \hline
			\vspace*{0mm}USD & \vspace*{0mm}Not feasible \cite{feng2004unambiguous}. & Both type-1 and type-2 errors are zero. \\
			\hline
			\vspace*{0mm} PSD symmetric case& Minimum error is non-zero. Only one of the states is declared, unless the prior probabilities take a particular value \cite{gupta2024error}. & Both type-1 and type-2 errors vanish \cite{regula2022postselected}; hence, it is equivalent to USD \cite{gupta2024error}. \\
			\hline
			\vspace*{0mm} PSD asymmetric case&Both type-1 and type-2 minimum errors are non-zero. It declares both states with non-zero probabilities.&Type-1 error remains non-zero and Type-2 error vanishes. So, it is more general than the symmetric case and USD.\\
			\hline
		\end{tabular}
	}
	\caption{Table summarizing the comparison among USD, postselected symmetric hypothesis testing, and postselected asymmetric hypothesis testing. The first column gives the type of discrimination, followed by the property in the rest two columns. 	\vspace*{-2mm} }
	\label{tab: diff}
\end{table}

	\item \textbf{Novel derivation and mathematical tools:} While deriving some of the results, we have employed novel derivations, such as the simplification of maximum acceptance in Theorems \ref{lem: slr_lem}, \ref{thm: maxAcceptanceNeqRho}, and \ref{thm: maxAcceptanceNeqSigma}, and the bounds given therein. We provide detailed proofs for these results. 
	
	\item \textbf{Insights and observations:} We  observe in Remark \ref{rem: compSym} that postselected asymmetric testing can be considered as a generalization of postselected symmetric testing when the support of the two states is equal. Remark \ref{rem: moreAsymThanSym} and \ref{rem: limitingUSD} also state that this holds even if the supports of the two states are unequal. Thus, postselected asymmetric testing is always more general than postselected symmetric testing, in the sense that results for symmetric testing can be obtained from results of asymmetric testing. This is along the line that even in conventional classical discrimination problem, results for symmetric testing can be derived from asymmetric testing by setting bound on type-1 error appropriately.  In Section \ref{sec: nequalSupp}, we will see that asymmetric testing achieves a higher acceptance than symmetric testing for this reason. This combined with our earlier observation that PSD generalizes USD, establishes the generality of our work. The relation between USD, PSD symmetric, and PSD asymmetric is summarized in Table \ref{tab: diff}. 
	\end{enumerate}
Now, we describe the notation followed by the organization.

\textit{Notation:} Let $\hilbert$ be the Hilbert space. $\mathcal{P}(\hilbert)$, and $\mathcal{D}(\hilbert)$ denote the set of all positive semidefinite and density operators over the Hilbert space $\hilbert$. $\I\in\mathcal{P}(\hilbert)$ is the identity operator. An operator $\Pi\in\mathcal{P}(\hilbert)$ is a projector/projection operator if $\Pi\Pi=\Pi$. For any $\nu\in\mathcal{P}(\hilbert)$, $\Pi_\nu$ denotes the projector onto the support of $\nu$, i.e., onto the subspace spanned by eigenvectors corresponding to the non-zero eigenvalues of $\nu$. $\|\nu\|_{\infty}$  and $\|\nu\|_{\infty,0}$  denote the largest and smallest non-zero eigenvalue of $\nu$ respectively, and $\Pi_\nu^{\max}$ and $\Pi_\nu^{\min}$ denote the eigenspace spanned by eigenvectors corresponding to the largest and smallest non-zero eigenvalue of $\nu$ respectively. Given a projector $\Pi$, $ \mathcal{P}(\Pi)\isdefinedas \{\nu\in\mathcal{P}(\hilbert): \Pi\nu\Pi = \nu \}$, and it represents the set of all positive semidefinite matrices having eigenvectors in the subspace corresponding to the projection operator $\Pi$. $\mathcal{S}(\Pi)\isdefinedas \{\nu\in\mathcal{D}(\hilbert): \Pi\nu\Pi=\nu\} \subset \mathcal{P}(\Pi)$ is a subset with all density operators of $\mathcal{P}(\Pi)$. For any $\nu\in\mathcal{P}(\hilbert)$ and real number $k$, $\nu^k$ denotes the operator obtained by replacing positive eigenvalues $e_i$ with $e_i^{k}$ while keeping the same eigenvectors.  For projection operators $\Pi_1,\Pi_2$, $\Pi_1>\Pi_2$ means that the subspace projected onto by $\Pi_1$ contains the subspace projected onto by $\Pi_2$. Similarly, $\Pi_1\neq \not>\not< \Pi_2$ means that the subspaces are not comparable: neither equal, nor does one contain the other. For  $\nu_1,\nu_2\in\mathcal{P}(\hilbert)$, $\nu_1-\nu_2\in\mathcal{P}(\hilbert)$ is also represented as $\nu_1\geq \nu_2$ or $\nu_2\leq\nu_1$. For $\nu_1,\nu_2\in\mathcal{P}(\hilbert)$, $ R_{\max}(\nu_1,\nu_2)=\left\|\nu_2^{-1/2}\nu_1\nu_2^{-1/2}\right\|_{\infty}$, and $R_{\min}(\nu_1,\nu_2)=\left\|\nu_2^{-1/2}\nu_1\nu_2^{-1/2}\right\|_{\infty,0}$ denote the largest and smallest non-zero eigenvalue of $\nu_2^{-1/2}\nu_1\nu_2^{-1/2}$ respectively. Note that $ R_{\max}(\nu_1,\nu_2)$ relates to max-relative entropy \cite{datta2009min}, which is defined as logarithm of $R_{\max}(\nu_1,\nu_2)$. Whenever this work (for example see Appendix \ref{sec: genProj} and \ref{sec: maxNormMinimization}), follow the tools developed in our previous work on the symmetric case \cite{gupta2024error}, those proofs are omitted and referenced as \cite{gupta2024error} accordingly. Note that despite the common approach, the analysis  yields new results and insights for asymmetric testing.

\begin{figure}[t]	
	\begin{center}
		\resizebox{0.9\linewidth}{!}
		{	\begin{tikzpicture}[
				node distance=0.5cm and 0.5cm,
				every node/.style={draw, minimum width=4cm, minimum height=1cm, align=center},
				arrow/.style={-Stealth, thick}
				]
					\node (L2) [text width=3.6cm, label=above:\textbf{\Large Section \ref{sec: equalSupp}}] at (0,0) {\textbf{Lemma \ref{lem: equivalence} } gives a parameterization of an arbitrary error-minimizing measurement. };
					\node (L3) [below=of L2, text width=3.6cm] {\textbf{Theorem \ref{lem: setAsym}} gives the set of all error-minimizing measurements.};
					\node (L4) [below=of L3, text width=3.6cm] {\textbf{Theorem \ref{lem: genAccAsym}} gives acceptance for an arbitrary error minimizing measurement.};
					\node (L5) [below=of L4, text width=3.6cm] { \textbf{Theorem \ref{thm: asymm}} maximizes acceptance over the set of all error-minimizing measurements.};
					
					\draw[arrow] (L2) -- (L3);
					\draw[arrow] (L3) -- (L4);
					\draw[arrow] (L4) -- (L5);
					
					\node (R1) [right=2mm of L2, yshift = -2.5mm, minimum width=4cm, text width=4cm, label=above:\textbf{ \Large Section \ref{sec: nequalSupp}}] {\textbf{Theorem \ref{lem: slr_lem}} gives error-minimizing measurements as a union of two sets. Each set represents a different condition on measurement operators.};
					\node (R2) [below=4.8mmof R1, minimum width=4cm, text width=4cm] {\textbf{Lemma \ref{lem: paraAsymNeq1}} and \textbf{Lemma \ref{lem: paraAsymNeq2}} gives parameterized form the elements of the to sets. };
					\node (R3) [below=4mmof R2, minimum width=4cm, text width=4cm] {\textbf{Theorem \ref{thm: acceAsymMin}} gives acceptance for an arbitrary error minimizing measurement.};
					\node (R4) [below=4mmof R3, minimum width=4cm, text width=4cm] {\textbf{Theorem \ref{thm: maxAcceptanceNeqRho}} and \textbf{Theorem \ref{thm: maxAcceptanceNeqSigma}} find maximum acceptance for the state $\rho$ and $\sigma$ respectively.};
					
					\node (R5) [right=2mm of R1, yshift=-6.3mm, minimum width=3cm, minimum height = 3cm, text width=2.9cm, label=above:\textbf{ \Large Section \ref{subsec: rgs}}] {For $\Pi_\rho>\Pi_\sigma$, we present set of all error-minimizing measurements and maximum acceptance in \textbf{Theorem \ref{lem: sr_lem}} and \textbf{Theorem \ref{thm: maxAcceptanceGr}}, respectively.};
					
					
					\draw[arrow] (R1) -- (R2);
					%
					\draw[arrow] (R2) -- (R3);
					\draw[arrow] (R3) -- (R4);
					
					
					
				\end{tikzpicture}
			}
		\end{center}
		\caption{Illustration showing the relations among various theorems and lemmas presented in Sections \ref{sec: equalSupp}, \ref{sec: nequalSupp}, and  \ref{subsec: rgs}. 		\vspace*{-5mm}
		}
	\label{fig: flow}
\end{figure}
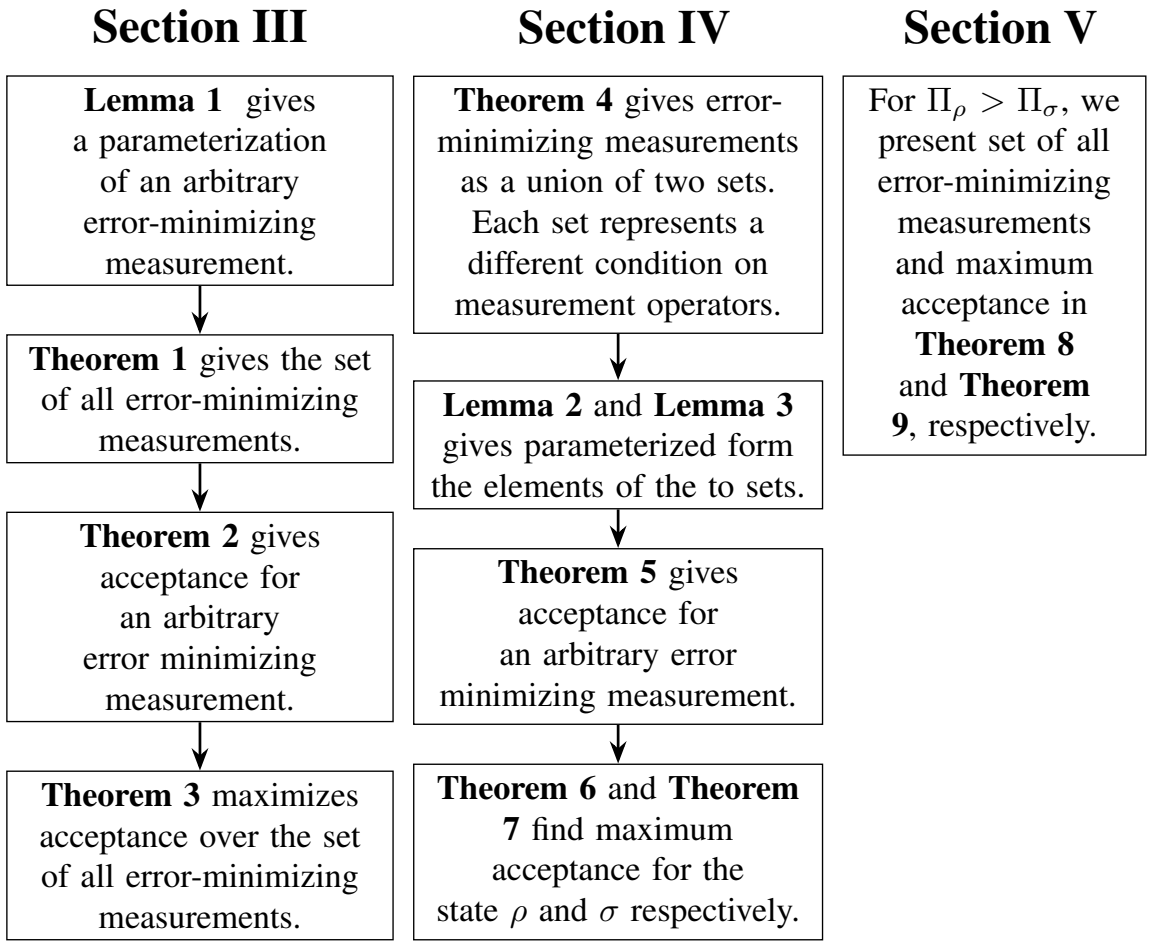

\textit{Organization:} In Section \ref{sec: system}, we introduce the system model, define the minimum error, and give its expression from the literature. We then define the set of all error-minimizing measurements, acceptance, and the maximum acceptance over this set. We divide the analysis into four cases based on the support of the pair of states $\rho$ and $\sigma$ to be discriminated as: (1) $ \Pi_\rho = \Pi_\sigma$, (2) $ \Pi_\rho\not = \not >\not <\Pi_\sigma$, (3) $ \Pi_\rho>\Pi_\sigma$, and (4) $ \Pi_\rho<\Pi_\sigma$. We find the error-minimizing measurements and maximum acceptance for these cases in the next three sections. Finally, we summarize the results and outline future work in the conclusion section. The appendices list important results from \cite{gupta2024error} used in this work and include some proofs to maintain the flow of the main text. We outline each section below. The flow of results in Section \ref{sec: equalSupp}, Section \ref{sec: nequalSupp}, and  Section \ref{subsec: rgs} is shown in Fig. \ref{fig: flow}.

\begin{enumerate}[wide, labelindent=0pt, leftmargin=0pt, listparindent=0pt]
	
	\item Section \ref{sec: equalSupp} discusses the case when the states have the same support. Our first goal is to find the exact structure of error-minimizing measurements. For this, we derive a series of equivalent statements in Lemma \ref{lem: equivalence}, which includes providing an error-minimizing measurement in parametric form. Writing the condition in the last statement from Lemma \ref{lem: equivalence} as a set, we give the set of all such measurements in Theorem \ref{lem: setAsym}. We also give a method for constructing an arbitrary error-minimizing measurement in terms of the mentioned parameters.
	
	\item Continuing in Section \ref{sec: equalSupp}, we have given closed-form expressions of state-wise acceptance in terms of the parameters for any error-minimizing measurement in Theorem \ref{lem: genAccAsym}. We then maximize the acceptance in Theorem \ref{thm: asymm}. We have also given a way to obtain a measurement that maximizes acceptance. We note that the maximum acceptance takes simple forms in some cases, as in the classical probability discrimination, where acceptance-maximizing measurement is easy to obtain. In the end in this section, we illustrate finding the maximum acceptance by an example. We also plot variation of the state-wise maximum acceptance w.r.t. type-1 error bound $\epsilon$.   
	
	\item In Section \ref{sec: nequalSupp}, we discuss the case $\Pi_\rho\not = \not >\not <\Pi_\sigma$, i.e., when support of the two state is neither equal, nor one contains the other. In this case, the minimum type-2 error is zero. We give the set of all error-minimizing measurements as a union of two sets in Theorem \ref{lem: slr_lem}. Lemma \ref{lem: paraAsymNeq1} and \ref{lem: paraAsymNeq2} give parameterization of these measurements for the two sets, respectively. Theorem \ref{thm: acceAsymMin} gives acceptance for an arbitrary error-minimizing measurement. Theorems \ref{thm: maxAcceptanceNeqRho} and \ref{thm: maxAcceptanceNeqSigma} give maximum acceptance for states $\rho$ and $\sigma$, respectively. In the following remarks, we provide a comparison of acceptance w.r.t. that obtained in the case of symmetric hypothesis testing.  We observe in Remark \ref{rem: accTakesVallueOne} a condition which leads to the maximum acceptance to 1. We note that, for large error bounds on type-1 error, rejection is not needed to obtain the minimum error. 
	
	\item Next, we analyze the case $\Pi_\rho>\Pi_\sigma$ in Section \ref{subsec: rgs}, following the same approach as in Section \ref{sec: nequalSupp}. We present the results on the set of all error-minimizing measurements and maximum acceptance in Theorem \ref{lem: sr_lem} and Theorem \ref{thm: maxAcceptanceGr}, respectively, and highlight the key differences from the results in Section \ref{sec: nequalSupp}.
	
\end{enumerate}

Section \ref{sec:conclusion} concludes the discussion by summarizing it and connecting it to the remaining literature. 

\section{System Model}
\label{sec: system}

	We consider an agent deployed to communicate the detection of a critical event using a qubit. If the event is observed, qubit $\rho'\in\mathcal{D}(\hilbert)$ is sent, which is received as state $\rho\in\mathcal{D}(\hilbert)$ due to channel conditions. If the event is not observed, qubit $\sigma'\in\mathcal{D}(\hilbert)$ is sent, which is received as state $\sigma\in\mathcal{D}(\hilbert)$. The receiver's goal is to determine whether the critical event was observed. We consider a detection strategy in which the receiver can also reject the test, or equivalently, declare it inconclusive, reducing errors when the receiver accepts and makes a decision. The goal is to minimize the error conditioned on making a decision, i.e., conditioned on the test outcome being accepted. As detecting the event is critical, we consider an upper bound $\epsilon$ on type-1 error (i.e., the error of detecting a critical event) and minimize type-2 error. Thus, the effective problem at the receiver is asymmetric hypothesis testing for postselected quantum state discrimination.

\begin{table}[b]
	\vspace*{-5mm}
	\centering
	\renewcommand{\arraystretch}{1.25}
	\begin{tabular}{||c||c|c||c||}
		\hline
		\multirow{2}{*}{Actual}&\multicolumn{3}{c|}{Probability of $\ldots$}    \\ \cline{2-4}
		state &declaring $\rho$&declaring $\sigma$ & rejecting the test\\
		\hline\hline
		\multirow{1}{*}{$\rho$}&{$\tr\lr{\Lr\rho}$ \ding{51}}&{$\tr\lr{\Ls\rho}$ \ding{55}} &\multirow{1}{*}{$1-\tr\lr{(\Lr+\Ls)\rho}$}\\
		\hline
		\multirow{1}{*}{$\sigma$}&{$\tr\lr{\Lr\sigma}$ \ding{55}}&{$\tr\lr{\Ls\sigma}$\ding{51} }&\multirow{1}{*}{$1-\tr\lr{(\Lr+\Ls)\sigma}$}\\
		\hline
	\end{tabular}
	\caption{Probability of getting various outcomes with corresponding actual state given in the first column of each row.}
	\label{tab: rightWrong}
\end{table}

At the receiver, this problem can be described as postselected discrimination of a quantum object that can be in one of the two quantum states $\rho\in\mathcal{D}(\hilbert)$ or $\sigma\in\mathcal{D}(\hilbert)$. Note that the goal of conventional state discrimination is to design a two-outcome measurement to determine whether the state is $\rho$ or $\sigma$. On the contrary, in postselected discrimination, a three-outcome quantum measurement is performed with positive operator valued measure (POVM) $\Lambda = \{\Lr,\Ls,\I-\Lr-\Ls\}$, where $\Lr\in \mathcal{P}(\hilbert),\Ls\in \mathcal{P}(\hilbert)$, and $\Lr+\Ls\leq \I$. The discrimination problem can be viewed as a three-outcome hypothesis testing problem. The first outcome corresponds to accepting the null hypothesis and declaring the state as $\rho$. The second outcome corresponds to accepting the alternative hypothesis and declaring the state as $\sigma$. The third outcome corresponds to rejecting the test. So, if the third outcome is observed, the testing is declared inconclusive. On measuring the object in the unknown state with the POVM $\Lambda$, the probability of various outcomes is summarized in Table \ref{tab: rightWrong}, with the marks (\ding{51}) and (\ding{55}) representing the correct and the wrong decisions, respectively.

We denote the set of all such three-outcome POVMs on the Hilbert space $\hilbert$ as $\mathcal{M}$, i.e., $\mathcal{M}\isdefinedas\{\Lambda=\{\Lr,\Ls,\I-\Lr-\Ls\}  
:\Lr\in \mathcal{P}(\hilbert),\Ls\in \mathcal{P}(\hilbert),\Lr+\Ls\leq \I \}.$
The first two outcomes as a whole are referred as accept outcome.  Since a decision is made only when the test is accepted/selected (in other words, when it results in one of the accepted outcomes) the outcome probabilities and corresponding errors are typically defined conditioned on the test acceptance. In particular, the postselected probability of any of the first two outcomes is defined as the probability of obtaining that outcome, given that one of the accept outcomes has been observed. Note that the probability of type-1 error is $\tr\lr{\Ls\rho}$ and hence the postselected type-1 error is 
\begin{align}
	\alpha(\Lambda) \isdefinedas \frac{\tr\lr{\Ls\rho}}{\tr\lr{\Lr\rho}+\tr\lr{\Ls\rho}}. \label{eq: defAlpha} 
\end{align} 
Similarly, the probability of the type-2 error is $\tr\lr{\Lr\sigma}$ and so the postselected type-2 error is
\begin{align}
	\beta(\Lambda) \isdefinedas \frac{\tr\lr{\Lr\sigma}}{\tr\lr{\Lr\sigma}+\tr\lr{\Ls\sigma}}. \label{eq: defBeta} 
\end{align} 

Note that above definitions is for POVM $\Lambda=\{\Lr,\Ls,\I-\Lr-\Ls\}\in\mathcal{M}$. The definitions can further be generalized for $\Lambda=\{\Lr,\Ls\}$, where $\Lr,\Ls\in\mathcal{P}(\hilbert)$. We denote the set of all such operators as $\mathcal{O}\isdefinedas\{\Lambda=\{\Lr,\Ls\}:\Lr\in \mathcal{P}(\hilbert),\Ls\in \mathcal{P}(\hilbert) \}.$


Since postselected type-1 error is less than $\epsilon$, the goal is to minimize postselected type-2 error for measurements satisfying this bound. The minimum postselected asymmetric error is defined next.

\begin{defn}[The minimum postselected asymmetric error]
	For a pair of states $\rho,\sigma\in\mathcal{D}(\hilbert)$ considered for discrimination, and a constant $0<\epsilon<1$, the minimum postselected asymmetric error $e_a(\rho,\sigma,\epsilon)\isdefinedas\inf_{\Lambda \in \mathcal{M}} \{\beta(\Lambda):\alpha(\Lambda)\leq \epsilon\}.$
\end{defn}
\noindent It is obtained in \cite[Theorem 1]{regula2022postselected} as
\begin{align}
	e_a(\rho,\sigma,\epsilon)=\lr{1+\frac{\epsilon}{1-\epsilon}\Omega(\rho,\sigma)}^{-1}. \label{eq: infAsym}
\end{align} 
Here, the function $\Omega\left(\rho,\sigma\right)$ is defined as
\begin{align}
	\Omega\left(\rho,\sigma\right)\isdefinedas\begin{cases}
		R_{\max}(\rho,\sigma)R_{\max}(\sigma,\rho), &\text{ if $\Pi_\rho=\Pi_\sigma$}, \\ \infty, & \text{ otherwise.}
	\end{cases} \label{eq: defOmega}
\end{align}
Note that $\Omega\left(\rho,\sigma\right)$ is related to Hilbert's projective metric  \cite{bushell1973hilbert} defined over set of PSD operators $\mathcal{P}(\hilbert)$.

Our goal is to obtain the set of all measurements that achieve the minimum error in \eqref{eq: infAsym}. We now formally define this set.
\begin{defn}
	The set of error minimizing measurements $$\mathcal{E}_a(\rho,\sigma,\epsilon) \isdefinedas \{\Lambda\in\mathcal{M}: \alpha(\Lambda)\leq \epsilon,\beta(\Lambda)=e_a(\rho,\sigma,\epsilon)\}.$$
\end{defn}

While the third `the test rejection' outcome helps in reducing the probability of error, it is practically desirable to reduce the probability of this outcome. State-wise acceptance, defined in \cite{gupta2023characterizing} as a performance metric for such measurements, gives the probability of `accepting the test', or equivalently `not rejecting the test', i.e., not getting the third outcome. If the actual state in the black box is $\rho$, acceptance is $A_{\rho}(\Lambda)\isdefinedas\tr\lr{(\Lr+\Ls)\rho}$. Similarly, if the actual state of the qubit is $\sigma$, acceptance is  $A_{\sigma}(\Lambda)\isdefinedas\tr\lr{(\Lr+\Ls)\sigma}.$ Although we have defined acceptance state-wise, we refer to it compactly as `acceptance' for brevity. Hence, from \eqref{eq: defAlpha} and \eqref{eq: defBeta},  the two errors can be written in terms of acceptances as $\alpha(\Lambda) = \frac{\tr\lr{\Ls\rho}}{A_{\rho}(\Lambda)}, \text{ and }
\beta(\Lambda) = \frac{\tr\lr{\Lr\sigma}}{A_{\sigma}(\Lambda)}$. 

In this paper, we aim to find the error minimizing measurement that maximizes the acceptance and corresponding state-wise acceptances it achieves. We define the maximum acceptance over the error minimizing set next.

\begin{defn}[The maximum acceptance]
	The maximum acceptance for the state $\rho$ and $\sigma$ is defined as $$A_{\rho}^a \isdefinedas \max_{\Lambda\in\mathcal{E}_a(\rho,\sigma,\epsilon)} A_{\rho}(\Lambda) \text{ and } A_{\sigma}^a\isdefinedas\max_{\Lambda\in\mathcal{E}_a(\rho,\sigma,\epsilon)} A_{\sigma}(\Lambda)  \quad \text{resp.}$$
\end{defn}

%

\subsection{Splitting cases}

\label{subsec: cases}

Our goal is to find $\mathcal{E}_a(\rho,\sigma,\epsilon)$, discuss properties of measurements from this set, and then evaluate $A_{\rho}^a$ and $A_{\sigma}^a$. First, however, we need to check whether a measurement exists that achieves the minimum error. The minimum error in \eqref{eq: infAsym} is given in terms of $\Omega(\rho,\sigma)$. When the supports of the states are equal, $\Omega(\rho,\sigma)$ is finite, so the minimum error is non-zero. In this case, an example of a measurement that minimizes the error is given in \cite{regula2022postselected}. When the supports of the two states are not equal, $\Omega(\rho,\sigma)$ is infinite. Then the minimum error can either (a) be made arbitrarily close to 0 but remains non-zero, or (b) be 0. \eqref{eq: infAsym} does not tell us which of the two occurs. We can check this by determining whether, for some measurement $\Lambda$, $\alpha(\Lambda)\leq \epsilon$ and $\beta(\Lambda)=0$ hold.

Note that the case of supports not being equal, i.e., $\Pi_\rho \neq \Pi_\sigma$, may correspond to three different cases: when the support of $\rho$ contains the support of $\sigma$, i.e., $\Pi_\rho>\Pi_\sigma$; when the support of $\sigma$ contains the support of $\rho$, i.e., $\Pi_\rho<\Pi_\sigma$; or when the supports are neither equal nor contained in one another, so they have some common part and each support has some extra part, i.e., $\Pi_\rho \not=\not<\not>\Pi_\sigma$. So, we get the following four cases.

\begin{enumerate}[label=(\textbf{\alph*}),wide, labelindent=0pt, leftmargin=0pt, listparindent=0pt]
	\item [\textbf{(0)}] $\Pi_\rho=\Pi_\sigma$ : In this case, achievability is known from \cite{regula2022postselected}.
	\item $\Pi_\rho \not=\not<\not>\Pi_\sigma$ : In this case, by substitution, it can be shown that $\Lambda = \{\I-\Pi_\sigma,c\Pi_\sigma,(1-c)\Pi_\sigma\}$ gives $\alpha(\Lambda) \leq \epsilon $ and $\beta(\Lambda) = 0$ for $0<c\leq \frac{\epsilon (1-\tr\lr{\Pi_\sigma\rho})}{(1-\epsilon)\tr\lr{\Pi_\sigma\rho}}$.
	
	\item $\Pi_\rho >\Pi_\sigma$ : In this case, by substitution, it can be shown that $\Lambda = \{\I-\Pi_\sigma,c\Pi_\sigma,(1-c)\Pi_\sigma\}$ gives $\alpha(\Lambda) \leq \epsilon $ and $\beta(\Lambda) = 0$ for $0<c\leq \frac{\epsilon (1-\tr\lr{\Pi_\sigma\rho})}{(1-\epsilon)\tr\lr{\Pi_\sigma\rho}}$.
	\item $\Pi_\rho <\Pi_\sigma$ : In this case, \eqref{eq: infAsym} shows that the minimum error is arbitrarily close to 0. Further, using the method in the proof of Lemma \ref{lem: noOperator}, one can show that the error cannot be made 0. By taking a sequence of measurements $\Lambda_n$ with $\alpha(\Lambda_n) \leq \epsilon$ and $\lim_{n\to \infty} \beta(\Lambda_n) = 0$, one can maximize $\limsup_{n\to\infty} A_\rho(\Lambda_n)$ and $\limsup_{n\to\infty} A_\sigma(\Lambda_n)$ to obtain a tight upper bound on acceptance. We skip this case due to space constraints.

\end{enumerate}
	This also shows why asymmetric case requires extra care in analysis. We shall now find $\mathcal{E}_a(\rho,\sigma,\epsilon)$, $A_{\rho}^a$, and $A_{\sigma}^a$ for first three cases in the three subsequent sections.

\section{Case: $\rho$ and $\sigma$ Have Same Support i.e. $\Pi_\rho=\Pi_\sigma$} \label{sec: equalSupp}	
	
	In this section, we study the PSD of states $\rho$ and $\sigma$ having equal support, i.e., $\Pi_\rho=\Pi_\sigma$. Our goal is to find all error-minimizing measurements $\mathcal{E}_a(\rho,\sigma,\epsilon)$ and the maximum acceptance achievable over this set. Essentially, we aim to find all measurements for which $\alpha(\Lambda)\leq \epsilon$ and $\beta(\Lambda)=e_a(\rho,\sigma,\epsilon)$. Since $\mathcal{E}_a(\rho,\sigma,\epsilon)$ is difficult to obtain directly, we first determine a series of equivalent conditions in Lemma \ref{lem: equivalence}. These conditions help observe properties of error-minimizing measurements, stated in Remarks \ref{rem: ratio}, \ref{rem: compSym}, and \ref{rem: nonZero}. The last statement of the lemma gives the exact structure of an arbitrary error-minimizing measurement, which we use to obtain the set of all error-minimizing measurements in Theorem \ref{lem: setAsym} in an easy-to-parameterize form. Based on Theorem \ref{lem: setAsym}, we give a method for constructing an arbitrary error-minimizing measurement in terms of certain parameters and express the acceptance in terms of these parameters in Theorem \ref{lem: genAccAsym}. We then derive the maximum acceptance in Theorem \ref{thm: asymm}. Because this expression is complicated, we provide simplified forms for specific cases in Corollaries \ref{cor: commute} and \ref{cor: rankOne}. In the end, we take an example of $\rho$ and $\sigma$ and plot $A_\rho^a$ and $A_\sigma^a$ w.r.t. $\epsilon$ for illustration. Thus, we provide a complete characterization of error-minimizing measurements for the equal-support case in this section.
	
	\subsection{Constraint on a measurement to be error minimizing}	
	As stated above, given the difficulty in obtaining $\Lambda$ from $\alpha(\Lambda)\leq \epsilon$ and $\beta(\Lambda)=e_a(\rho,\sigma,\epsilon)$ directly, the following lemma states equivalent conditions for $\Lambda \in \mathcal{O}$.

\begin{lemma} \label{lem: equivalence} For $\Lambda=\{\Lambda_{\rho},\Lambda_{\sigma}\}\in\mathcal{O}$, the following statements are equivalent,
	\begin{enumerate}[label={$\mathrm{\arabic*})$}]
		\item $\alpha(\Lambda)\leq\epsilon \ \text{and} \ \beta(\Lambda) = \beta_{\epsilon}(\rho,\sigma)$,
		\vspace{3pt}
		\item $\displaystyle\frac{\tr(\Lambda_{\sigma} \rho)}{\tr(\Lambda_{\rho} \rho)} = \frac{\epsilon}{1-\epsilon}$ and $\displaystyle\frac{\tr(\Lambda_{\sigma} \sigma)}{\tr(\Lambda_{\rho} \sigma)}= \Omega(\rho,\sigma) \frac{\tr(\Lambda_{\sigma} \rho)}{\tr(\Lambda_{\rho} \rho)}$,
		\vspace{3pt}
		
		\item $\displaystyle\frac{\tr(\Lambda_{\sigma} \sigma)}{\tr(\Lambda_{\rho} \sigma)} = \frac{\epsilon}{1-\epsilon}\Omega(\rho,\sigma)$, $\displaystyle{\sigma^{1/2}\Lambda_{\rho}\sigma^{1/2}} \in\mathcal{P}(\Tau^{\max})$ and $\ds {\sigma^{1/2}\Lambda_{\sigma}\sigma^{1/2}} \in\mathcal{P}(\Tau^{\min})$, with $\Tau^{\max}\isdefinedas\Pi^{\max}_{\sigma^{-1/2}\rho\sigma^{-1/2}}$ and $\Tau^{\min}\isdefinedas\Pi^{\min}_{\sigma^{-1/2}\rho\sigma^{-1/2}}$,
		\vspace{3pt}

		\item $\displaystyle\frac{\tr(\Lambda_{\sigma} \sigma)}{\tr(\Lambda_{\rho} \sigma)} = \frac{\epsilon}{1-\epsilon}\Omega(\rho,\sigma)$, $\displaystyle\Lambda_{\rho} \in \cp(\I-\Pi_\sigma+\proj^{\max})$ and $\Lambda_{\sigma} \in\cp(\I-\Pi_\sigma+\proj^{\min})$, where $\proj^{\max}\isdefinedas\Pi_{\sigma^{-1/2}\Tau^{\max}\sigma^{-1/2}}$ and $\proj^{\min}\isdefinedas\Pi_{\sigma^{-1/2}\Tau^{\min}\sigma^{-1/2}}$,
		\vspace{3pt}
		
		\item $\displaystyle\Lambda_{\rho} = c\frac{\psi_{\max}}{\tr\lr{\psi_{\max}\sigma}}$ and $\ds \Lambda_{\sigma} = c\frac{\epsilon}{1-\epsilon}\Omega(\rho,\sigma)\frac{\psi_{\min}}{\tr\lr{\psi_{\min}\sigma}}$, 	where $c$ is any positive constant, and $\psi_{\max}\in\mathcal{S}(\I-\Pi_\sigma+\proj^{\max})$,  $\psi_{\min}\in\mathcal{S}(\I-\Pi_\sigma+\proj^{\min})$.
	\end{enumerate} 
	\begin{proof}
		Proof is given in Appendix \ref{sec: proofOfLemma1}.
	\end{proof}
\end{lemma}

In this lemma, $\mathrm{1)}$ states the definition that the operator $\Lambda$ achieves the minimum asymmetric error. $\mathrm{2)}$ means that, at the minimum $\beta(\Lambda)$, i.e. $\beta(\Lambda)=\beta_{\epsilon}(\rho,\sigma)$, $\alpha(\Lambda)$ has to be maximum i.e. $\alpha(\Lambda)=\epsilon$ and states this as a condition on the ratio $\frac{\tr(\Lambda_{\sigma} \rho)}{\tr(\Lambda_{\rho} \rho)}$ and $\frac{\tr(\Lambda_{\sigma} \sigma)}{\tr(\Lambda_{\rho} \sigma)}$. $\mathrm{3)}$ restates the second equality in $\mathrm{2)}$ as an equivalent constraint on $\sigma^{1/2}\Lambda_\rho\sigma^{1/2}$ and $\sigma^{1/2}\Lambda_\sigma\sigma^{1/2}$. $\mathrm{ 4)}$ is obtained by translating the constraints on $\sigma^{1/2}\Lambda_\rho\sigma^{1/2}$ and $\sigma^{1/2}\Lambda_\sigma\sigma^{1/2}$ to equivalent constraints on $\Lr$ and $\Ls$. $\mathrm{5)}$ gives $\Lr$ and $\Ls$ in equivalent parametric form. Overall, Lemma \ref{lem: equivalence} states equivalent constraints on $\Lambda$ that ensure postselected asymmetric error minimization. Based on Lemma \ref{lem: equivalence}, we next present observations regarding error-minimizing measurements in the following three remarks.

\begin{remark} \label{rem: ratio}
	From $\mathrm{3)}$ in Lemma \ref{lem: equivalence}, for any error-minimizing measurement, we have 
	$\displaystyle{\sigma^{1/2}\Lambda_{\rho}\sigma^{1/2}} \in\mathcal{P}(\Tau^{\max})$ and $\ds {\sigma^{1/2}\Lambda_{\sigma}\sigma^{1/2}} \in\mathcal{P}(\Tau^{\min})$. Following (21) and (22) in the proof Theorem 3 in \cite{gupta2024error}, note that for any error-minimizing measurement, $		\frac{\tr\lr{\Lr \rho}}{\tr\lr{\Lr \sigma}}=R_{\max}(\rho,\sigma)\text{ and } \frac{\tr\lr{\Ls \rho}}{\tr\lr{\Ls \sigma}}=R_{\min}(\rho,\sigma).$
\end{remark}

\begin{remark} \label{rem: compSym}
	Note statement $3)$ in Lemma \ref{lem: equivalence}, which gives one form of constraints on $\Lambda$ for error minimization. Similar constraints for error minimization were obtained in \cite[Theorem 1]{gupta2024error} for postselected symmetric hypothesis testing, with prior probabilities of the states taken as $p_\rho$ and $p_\sigma$. \cite[Theorem 1]{gupta2024error} stated three different constraints for the three cases $\mathcal{C}1$, $\mathcal{C}2$, and $\mathcal{C}3$, corresponding to $p_\rho>p_\rho^*$, $p_\rho<p_\rho^*$, and $p_\rho=p_\rho^*$, respectively, where $p_\rho^*$ depends on $\rho$ and $\sigma$. Taking $\epsilon\to 0$ in statement $3)$ in Lemma \ref{lem: equivalence} gives the exact condition for $\mathcal{C}1$ in \cite[Theorem 1]{gupta2024error}, and taking $\epsilon\to 1$ gives the exact condition obtained in $\mathcal{C}2$. Compared with $\mathcal{C}3$ in \cite[Theorem 1]{gupta2024error}, the asymmetric case has the additional condition $\frac{\tr(\Lambda_{\sigma} \sigma)}{\tr(\Lambda_{\rho} \sigma)} = \frac{\epsilon}{1-\epsilon}\Omega(\rho,\sigma)$. Thus, error-minimizing measurements for the symmetric case can be obtained by taking the union of all error-minimizing measurements for the asymmetric case as $\epsilon$ varies over $0<\epsilon<1$. Therefore, all results for the symmetric case can be derived from those for the asymmetric case. Denoting maximum acceptances for postselected symmetric testing as $A_\rho^s$ and $A_\sigma^a$ (studied in detail in \cite{gupta2024error}), we see that for $\mathcal{C}1$, $A_\rho^s = \lim_{\epsilon\to 0} A_\rho^a$ and $A_\sigma^s = \lim_{\epsilon\to 0} A_\sigma^a$. Similarly, for $\mathcal{C}2$, $A_\rho^s = \lim_{\epsilon\to 1} A_\rho^a$ and $A_\sigma^s = \lim_{\epsilon\to 1} A_\sigma^a$. For $\mathcal{C}3$, we get $A_\rho^s = \max_{0<\epsilon<1} A_\rho^a$ and $A_\sigma^s = \max_{0<\epsilon<1} A_\sigma^a$.
\end{remark}

\begin{remark} \label{rem: nonZero}
	A condition similar to $3)$ in Lemma \ref{lem: equivalence} is obtained for error-minimizing measurements in postselected {symmetric} hypothesis testing in \cite[Theorem 1]{gupta2024error}. In that work, either $\sigma^{1/2}\Lambda_{\rho}\sigma^{1/2}$ or $\sigma^{1/2}\Lambda_{\sigma}\sigma^{1/2}$ is always zero for error-minimizing measurements, except when the prior probability takes a specific value. As noted in \cite[Corollary 1]{gupta2024error}, these measurements declare only one state, depending on the prior probability. In contrast, here it is not required that at least one of $\sigma^{1/2}\Lambda_{\rho}\sigma^{1/2}$ and $\sigma^{1/2}\Lambda_{\sigma}\sigma^{1/2}$ be zero; thus, error-minimizing measurements can declare either states.
\end{remark}

\subsection{The error minimizing measurement set}

Now, using $\mathrm{5)}$ from Lemma \ref{lem: equivalence}, the following theorem gives the set of all measurements that achieve the minimum postselected asymmetric error. 

\begin{theorem} \label{lem: setAsym}
	The set of all measurements that minimize the postselected asymmetric error is
	\begin{align}
		\mathcal{E}_a&(\rho,\sigma,\epsilon)=\Big\{\{\Lambda_{\rho},\Lambda_{\sigma},\I-\Lambda_{\rho}-\Lambda_{\sigma}\}: \nonumber \\
		&\Lr=c\frac{\psi_{\max}}{\tr\lr{\psi_{\max}\sigma}},
		\Ls=c\frac{\epsilon}{1-\epsilon}\Omega(\rho,\sigma)\frac{\psi_{\min}}{\tr\lr{\psi_{\min}\sigma}},\nonumber \\ &\psi_{\max}\in\mathcal{S}(\I-\Pi_\sigma+\proj^{\max}),
		\psi_{\min}\in \mathcal{S}(\I-\Pi_\sigma+\proj^{\min}),\nonumber \\
		&0<c\leq\left\|\frac{\psi_{\max}}{\tr\lr{\psi_{\max}\sigma}}+\frac{\epsilon \Omega(\rho,\sigma)}{1-\epsilon}\frac{\psi_{\min}}{\tr\lr{\psi_{\min}\sigma}}\right\|^{-1}_{\infty}\Big\}.\nonumber 
	\end{align}
	\begin{proof}
		From the equivalence of $\mathrm{1)}$ and $\mathrm{5)}$ in Lemma \ref{lem: equivalence}, for  $c>0,\psi_{\max}\in
		\mathcal{S}(\I-\Pi_\sigma+\proj^{\max}),\psi_{\min}\in
		\mathcal{S}(\I-\Pi_\sigma+\proj^{\min})$, we get
		\begin{align}
			&\left\{	\alpha(\Lambda)\leq\epsilon, \beta(\Lambda) = \beta_{\epsilon}(\rho,\sigma)\right\} \nonumber \\
			&\Leftrightarrow\left\{\Lr=\frac{c\psi_{\max}}{\tr\lr{\psi_{\max}\sigma}}, \Ls=\frac{c\epsilon}{1-\epsilon}\frac{\Omega(\rho,\sigma)\psi_{\min}}{\tr\lr{\psi_{\min}\sigma}}\right\}. \label{eq: partSubsetLambda}
		\end{align}
		For a valid measurement, an additional condition $\Lr+\Ls\leq \I$ is required. Thus, we get $\Lambda_\rho+\Lambda_\sigma\leq \I\Leftrightarrow$
		\begin{align}
			&c\lr{\frac{\psi_{\max}}{\tr\lr{\psi_{\max}\sigma}}+ \frac{\epsilon}{1-\epsilon}\Omega(\rho,\sigma)\frac{\psi_{\min}}{\tr\lr{\psi_{\min}\sigma}}}\leq \I\\
			&\Leftrightarrow c\left\|{\frac{\psi_{\max}}{\tr\lr{\psi_{\max}\sigma}}+ \frac{\epsilon}{1-\epsilon}\Omega(\rho,\sigma)\frac{\psi_{\min}}{\tr\lr{\psi_{\min}\sigma}}}\right\|_{\infty}\leq 1\\
			&\Leftrightarrow c\leq \left\|{\frac{\psi_{\max}}{\tr\lr{\psi_{\max}\sigma}}+ \frac{\epsilon}{1-\epsilon}\Omega(\rho,\sigma)\frac{\psi_{\min}}{\tr\lr{\psi_{\min}\sigma}}}\right\|^{-1}_{\infty}.
		\end{align}
		Combining the above bound on $c$ with \eqref{eq: partSubsetLambda}, we get the set of all the error minimizing measurements.
	\end{proof}
\end{theorem}

\subsection{Constructing an arbitrary error minimizing measurement}

Based on the measurement structure obtained in Theorem \ref{lem: setAsym}, we next provide steps to construct an arbitrary error-minimizing measurement as follows.

	\begin{enumerate}
		\item Pick $\psi_{\max}\in\mathcal{S}(\I-\Pi_\sigma+\proj^{\max})$,  $\psi_{\min}\in	\mathcal{S}(\I-\Pi_\sigma+\proj^{\min})$. 
		\item Pick $ \ds c\leq \left\|{\frac{\psi_{\max}}{\tr\lr{\psi_{\max}\sigma}}+ \frac{\epsilon}{1-\epsilon}\Omega(\rho,\sigma)\frac{\psi_{\min}}{\tr\lr{\psi_{\min}\sigma}}}\right\|^{-1}_{\infty}.$
		\vspace{2pt}
		\item Find $\ds \Lr=\frac{c\psi_{\max}}{\tr\lr{\psi_{\max}\sigma}}$ and $\ds \Ls=\frac{c\epsilon}{1-\epsilon}\frac{\Omega(\rho,\sigma)\psi_{\min}}{\tr\lr{\psi_{\min}\sigma}}$.
		\vspace{3pt}
		\item The measurement POVM is $\Lambda=\{\Lambda_{\rho},\Lambda_{\sigma},\I-\Lambda_{\rho}-\Lambda_{\sigma}\}$.
	\end{enumerate}
	This is the most general way to construct a POVM that achieves the minimum postselected asymmetric error. The above method gives us freedom in choosing a measurement in the sense that any desired subset of measurements from this set can be obtained by appropriately choosing free variables $\psi_{\max}, \psi_{\min}$, and $c$. We now evaluate acceptance for such an error-minimizing measurement in the next theorem.
	
	\subsection{Acceptance for an error minimizing measurement}
	
\begin{theorem} \label{lem: genAccAsym}
	On performing measurement with an arbitrary error-minimizing measurement $\Lambda\in \mathcal{E}_a(\rho,\sigma,\epsilon)$, i.e. at $\ds \Lr=\frac{c \ \psi_{\max}}{\tr\lr{\psi_{\max}\sigma}},\Ls=\frac{c\ \epsilon}{1-\epsilon}\frac{\Omega(\rho,\sigma)\ \psi_{\min}}{\tr\lr{\psi_{\min}\sigma}}$, with $\psi_{\max}$, $\psi_{\min}$ and $c$ as in Theorem \ref{lem: setAsym}, acceptance for the states $\rho$ and $\sigma$ are given respectively as
	\begin{gather}
		A_\rho(\Lambda)={\frac{c R_{\max}(\rho,\sigma) }{1-\epsilon}}, \text{ and }
		A_\sigma(\Lambda)\!=\!{c\!+\!\frac{c\epsilon\Omega(\rho,\sigma)}{1-\epsilon}}.
	\end{gather}
	\begin{proof} Proof is given in Appendix \ref{sec: proofOfTheorem2}
	\end{proof}
\end{theorem}

\begin{remark} \label{rem: dependOnC}
	From Theorem \ref{lem: genAccAsym}, note that $A_\rho(\Lambda)$ and $A_\sigma(\Lambda)$ depend only on $c$. Further, $A_\rho(\Lambda)$ and $A_\sigma(\Lambda)$ are positive linear function of $c$. So, we need to maximize $c$ corresponding to the error-minimizing measurements in the set $\mathcal{E}_a(\rho,\sigma,\epsilon)$ to obtain the maximum acceptance for $\rho$ and $\sigma$. Hence, the state wise acceptance for both states are maximized at same $c$. 	
\end{remark}

\subsection{The maximum achievable acceptance}
Following the observation in Remark \ref{rem: dependOnC}, we now derive the maximum acceptance in the next theorem by maximizing $c$.

\begin{theorem} \label{thm: asymm}
	For PSD of $\rho$ and $\sigma$ with $\Pi_\rho=\Pi_\sigma$, the maximum state-wise acceptance achievable by any error minimizing measurement is
	\begin{gather*}
		A_\rho^a=\frac{r}{1-\epsilon}\Upsilon_{\Tau^{\max},\Tau^{\min}}\lr{\sigma^{1/2}\Pi_{\proj^{\max}+\proj^{\min}}\sigma^{1/2},r}R_{\max}(\rho,\sigma)\\
		\text{ and } A_\sigma^a=\Upsilon_{\Tau^{\max},\Tau^{\min}}\lr{\sigma^{1/2}\Pi_{\proj^{\max}+\proj^{\min}}\sigma^{1/2},r}, 
	\end{gather*}
	where $\ds r=\lr{1+\frac{\epsilon}{1-\epsilon}\Omega(\rho,\sigma)}^{-1}$, and for $\Pi_1,\Pi_2$ such that $\tr\lr{\Pi_1\Pi_2}=0$, \ 
	$\Upsilon_{\Pi_1,\Pi_2}(\sigma,r)\isdefinedas\{\max c: c(r\psi_1+(1-r)\psi_2)\leq\sigma : \psi_1\in\mathcal{S}(\Pi_1),\psi_2\in\mathcal{S}(\Pi_2)\}$.
	\begin{proof}
		From Theorem \ref{lem: genAccAsym}, for any $\Lambda\in \mathcal{E}_a(\rho,\sigma,\epsilon)$, we get
		\begin{gather}
			A_\rho^a=\lr{\max_{\Lambda\in \mathcal{E}_a(\rho,\sigma,\epsilon)} c}\lr{\frac{1}{1-\epsilon}}R_{\max}(\rho,\sigma), \label{eq: aRhoAsym}\\
			A_\sigma^a=\lr{\max_{\Lambda\in \mathcal{E}_a(\rho,\sigma,\epsilon)} c}\lr{1+\frac{\epsilon}{1-\epsilon}\Omega(\rho,\sigma)}. \label{eq: aSgmAsym}
		\end{gather}
		Further, note that $$\ds c\leq \left\|\frac{\psi_{\max}}{\tr\lr{\psi_{\max}\sigma}}+\frac{\epsilon}{1-\epsilon}\Omega(\rho,\sigma)\frac{\psi_{\min}}{\tr\lr{\psi_{\min}\sigma}}\right\|^{-1}_{\infty}$$ for all $\Lambda\in \mathcal{E}_a(\rho,\sigma,\epsilon)$. Hence,  $\max_{\Lambda\in \mathcal{E}_a(\rho,\sigma,\epsilon)} c $
		\begin{align}
			&= \!\!\!\!\!\!\!\max_{\substack{\psi_{\max}\in\mathcal{S}(\I-\Pi_\sigma+\proj^{\max}),\\\psi_{\min}\in\mathcal{S}(\I-\Pi_\sigma+\proj^{\min})}} \left\|\frac{\psi_{\max}}{\tr\lr{\psi_{\max}\sigma}}+\frac{\epsilon}{1-\epsilon}\frac{\Omega(\rho,\sigma)\psi_{\min}}{\tr\lr{\psi_{\min}\sigma}}\right\|^{-1}_{\infty}\nonumber \\
			&=\frac{\Upsilon_{\Tau^{\max},\Tau^{\min}}\lr{\sigma^{1/2}\Pi_{\proj^{\max}+\proj^{\min}}\sigma^{1/2},\frac{1}{1+\frac{\epsilon}{1-\epsilon}\Omega(\rho,\sigma)}}}{1+\frac{\epsilon}{1-\epsilon}\Omega(\rho,\sigma)}.\label{eq: maxMaxAsymCProof}
		\end{align}
		\eqref{eq: maxMaxAsymCProof} follows from Lemma \ref{lem: doubleMin} in Appendix \ref{sec: maxNormMinimization}. Substituting it in \eqref{eq: aRhoAsym} and \eqref{eq: aSgmAsym}, the result follows. 
	\end{proof}
\end{theorem}

The maximum acceptance expression is obtained in terms of $\Upsilon_{\cdot,\cdot}(\cdot,\cdot)$. We now present simplified forms of $\Upsilon_{\cdot,\cdot}(\cdot,\cdot)$ for special cases in the next two corollaries, which can be utilized to obtain closed-form expressions of acceptances in the corresponding cases.  Please refer to \cite[Appendix D]{gupta2024error} for more properties of $\Upsilon_{\cdot,\cdot}(\cdot,\cdot)$.

\begin{corollary} \label{cor: commute} When $\rho$ and $\sigma$ commute, $\Upsilon_{\cdot,\cdot}(\cdot,\cdot)$  is
	\begin{align*}
		&\Upsilon_{\Tau^{\max},\Tau^{\min}}\lr{\sigma^{1/2}\Pi_{\proj^{\max}+\proj^{\min}}\sigma^{1/2},r} =\\
		&\lr{\!1\!+\!\lr{\!\frac{\epsilon\Omega(\rho,\sigma)}{1-\epsilon}\!}^{\!\!-1}\!}\!\!\min\lr{\!\frac{\epsilon\Omega(\rho,\sigma)}{1-\epsilon}{\tr\lr{\Tau^{\max}\sigma}},{\tr\lr{\Tau^{\min}\sigma}}\!}.
	\end{align*}
	Substituting it into $A_\rho^a$ and $A_\sigma^a$ in Theorem \ref{thm: asymm}, we obtain closed forms for $A_\rho^a$ and $A_\sigma^a$. Commuting $\rho$ and $\sigma$ corresponds to classical states, i.e., density operators corresponding to probability distributions. Hence, the maximum acceptance obtained in this way holds for postselected discrimination between two probability distributions. 
	
	\begin{proof} If $\rho$ and $\sigma$ commute, then $\sigma^{-1/2}\rho\sigma^{-1/2}$ also commutes with $\rho$ and $\sigma$, and hence with $\Tau^{\max}$ or $\Tau^{\min}$. Hence, we get $\proj^{\max}=\Pi_{\sigma^{-1/2}\Tau^{\max}\sigma^{-1/2}}=\Pi_{\sigma^{-1}\Tau^{\max}}=\Pi_{\Tau^{\max}}=\Tau^{\max}$, and similarly $\proj^{\min}=\Tau^{\min}$. Also, since $\proj^{\max}$ and $\proj^{\min}$ are orthogonal projectors and commute with $\sigma$, we have
		\begin{align*}
			\sigma^{1/2}\Pi_{\proj^{\max}+\proj^{\min}}\sigma^{1/2} = \sigma^{1/2}\lr{\proj^{\max}+\proj^{\min}}\sigma^{1/2} \\
			= \sigma\lr{\proj^{\max}+\proj^{\min}}= \sigma\lr{\Tau^{\max}+\Tau^{\min}}.
		\end{align*}
		Since $\Tau^{\max}$ and $\Tau^{\min}$ are orthogonal, Lemma D.2 from \cite[Appendix D]{gupta2024error} gives $\Upsilon_{\Tau^{\max},\Tau^{\min}}\lr{\sigma^{1/2}\Pi_{\proj^{\max}+\proj^{\min}}\sigma^{1/2},r}$
		\begin{align}
			&=\Upsilon_{\Tau^{\max},\Tau^{\min}}\lr{\sigma\lr{\Tau^{\max}+\Tau^{\min}},r}\nonumber \\
			&{=} \min\lr{\frac{\tr\lr{\Tau^{\max}  \sigma}}{r},\frac{\tr\lr{\Tau^{\min} \sigma}}{1-r}}. \label{eq: simplifingUpsilon}
		\end{align}
		Here, \eqref{eq: simplifingUpsilon} follows from \cite[Appendix D]{gupta2024error}. Now, substituting $r=\lr{1+\frac{\epsilon\Omega(\rho,\sigma)}{1-\epsilon}}^{-1}$ in \eqref{eq: simplifingUpsilon}, followed by taking $\lr{1+\lr{\frac{\epsilon\Omega(\rho,\sigma)}{1-\epsilon}}^{-1}}$ common, we get the expression stated in the corollary.
	\end{proof}
\end{corollary}
\begin{corollary} \label{cor: rankOne} When $\Tau^{\max}$ and $\Tau^{\min}$ are rank-1 projectors, i.e. the eigenspaces corresponding to the maximum and minimum eigenvalue of $\sigma^{-1/2}\rho\sigma^{-1/2}$ are both one dimensional vector-space, $\Upsilon_{\cdot,\cdot}(\cdot,\cdot)$ simplifies as
	\begin{align*}
		&\Upsilon_{\Tau^{\max},\Tau^{\min}}\lr{\sigma^{1/2}\Pi_{\proj^{\max}+\proj^{\min}}\sigma^{1/2},r}\\
		&=R_{\min}\lr{\sigma^{1/2}\Pi_{\proj^{\max}+\proj^{\min}}\sigma^{1/2},r\Tau^{\max}+(1-r)\Tau^{\min}}.
	\end{align*}
	This simplification follows from Lemma D.1 in \cite[Appendix D]{gupta2024error}. Substituting it in $A_\rho^a$ and $A_\sigma^a$ in Theorem \ref{thm: asymm}, we obtain $A_\rho^a$ and $A_\sigma^a$ for the case when $\Tau^{\max}$ and $\Tau^{\min}$ have  rank one.
\end{corollary}

We now give plot of $A_\rho^a$ and $A_\sigma^a$ w.r.t. $\epsilon$ for an example.

\subsection{Numerical results}
	Now, we present an example illustrating how to find $A_\rho^a$ and $A_\sigma^a$. In this example, For $0<\mu<1$, we take $\rho = (1-\mu)|+\rangle\langle+|+(\mu)|-\rangle\langle-| $
	$= 0.5 |0 \rangle\langle 0 | + (0.5-\mu) |0 \rangle\langle 1 | + (0.5-\mu) |1 \rangle\langle 0 | + 0.5 |1 \rangle\langle 1 | $
	 and $\sigma = 0.75|0\rangle\langle0|+0.25|1\rangle\langle1|$.  $\rho$ depends on $\mu$, and we get different $\rho$ by varying $\mu$. We plot $A_\rho^a$ and $A_\sigma^a$ with respect to $\epsilon$. The plots show that it is hard to foresee, by intuition alone, how $A_\rho^a$ and $A_\sigma^a$ vary with $\epsilon$.

\begin{figure}[h]
		\vspace*{-4mm}
		\centering
		\includegraphics[scale=0.65]{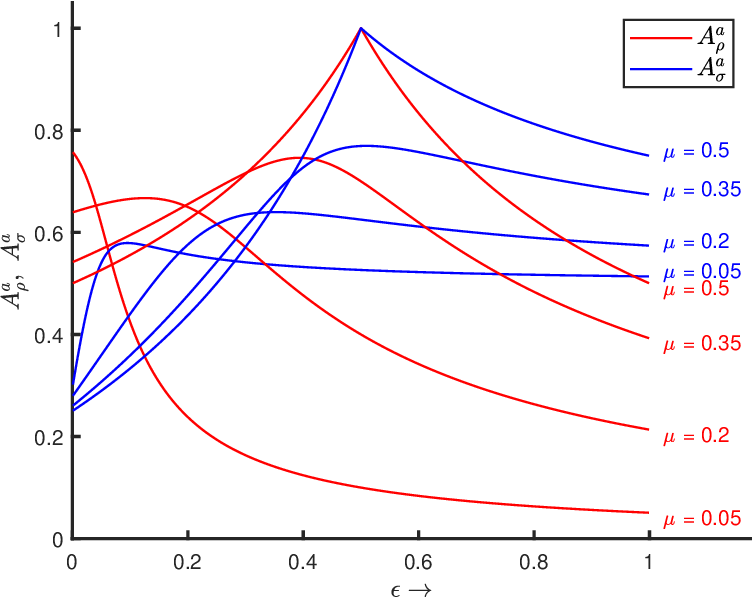} 
		\caption{The plot shows the maximum acceptances $A_\rho^a$ and $A_\sigma^a$ with respect to $\epsilon$ for different value of parameter $\mu$}
		\label{fig: plotEpVSAcc}
		\vspace*{-2mm}
	\end{figure}

	For compactness, we write $\mu' = \sqrt{3}(1-2\mu)$, and $\mu'' = \sqrt{1+\mu'^2}$. Then, the eigenvalues of $\sigma^{-1/2}\rho\sigma^{-1/2}$ are $\ds \frac{2}{3}[2 + \mu''] $ and $\ds \frac{2}{3}[2 - \mu''] $ with corresponding eigenvectors $\mu'|0\rangle + (1+\mu'')|1\rangle$ and $(1+\mu'')|0\rangle -\mu'|1\rangle $. Normalizing eigenvectors and taking outer product, we get 
	\begin{align*}
		\Tau^{\max} &=\frac{(\mu'|0\rangle + (1+\mu'')|1\rangle) (\mu'\langle 0| + (1+\mu'')\langle1|)}{\mu'^2+(1+\mu'')^2},\\
		\Tau^{\min} &= \frac{((1+\mu'')|0\rangle-\mu'|1\rangle ) ((1+\mu'')\langle 0 | -\mu'\langle 1|  )}{\mu'^2+(1+\mu'')^2}.
	\end{align*}
	Using eigenvalues of $\sigma^{-1/2}\rho\sigma^{-1/2}$, we get $\Omega(\rho,\sigma) = (2+\mu'')/(2-\mu'')$. Note that $\Tau^{\max}$ and $\Tau^{\min}$ are rank-1 in this case, so we can use Corollary \ref{cor: rankOne}. Hence, we obtain $r = \lr{1+\frac{\epsilon}{1-\epsilon}\Omega(\rho,\sigma)}^{-1}$ and $\Upsilon = R_{\min}(\sigma, r\Tau^{\max}+(1-r)\Tau^{\min})$. From Theorem \ref{thm: asymm}, we get $A_{\sigma}^a = \Upsilon \text{ and }A_{\rho}^a = \frac{r}{1-\epsilon}\frac{2}{3}(2+\mu'')\Upsilon.$ Next, we vary $\epsilon$ and observe the variation of $A_\rho^a$ and $A_\sigma^a$ for different values of $\mu$. The resulting plots are shown in Fig. \ref{fig: plotEpVSAcc}.
	
It is hard to predict the above variation by intuition or to obtain a simpler form in terms of $\epsilon$, except when $\mu=0.5$. At $\mu = 0.5$, we get $\rho = 0.5\I$, and $\rho$ and $\sigma$ commute. In this case, $\mu' = 0, \mu'' = 1,\Omega(\rho,\sigma) = 3$, and $r = (1-\epsilon)/(1+2\epsilon)$. Further, $\Tau^{\max} = |1\rangle\langle1|$, and $\Tau^{\min} = |0\rangle\langle0|$, so $\tr\lr{\Tau^{\max}\sigma} = 0.25$ and $\tr\lr{\Tau^{\min}\sigma} = 0.75$. Using Corollary \ref{cor: commute}, we get $\Upsilon =\frac{1+2\epsilon}{4} \min\lr{\frac{1}{1-\epsilon}, \frac{1}{\epsilon}}$. Thus $A_\sigma^a = \frac{1+2\epsilon}{4} \min\lr{\frac{1}{1-\epsilon}, \frac{1}{\epsilon}}$ and $A_\rho^a = \frac{1}{2}\min\lr{\frac{1}{\epsilon},\frac{1}{1-\epsilon}}$. Hence, we obtain the sharp corner for $\mu=0.5$ plots at $\epsilon = 0.5$. 

This completes the discussion of postselected asymmetric hypothesis testing for states with equal support. Next, we discuss the case $\Pi_\rho\neq\not>\not<\Pi_\sigma$.

\section{Case: $\rho$ and $\sigma$ Neither Have The Same Support, Nor One Contains The Other i.e. $\Pi_\rho\neq\not>\not<\Pi_\sigma$}
\label{sec: nequalSupp}

As already discussed in Subsection \ref{subsec: cases} that for the case $\Pi_\rho\neq\not>\not<\Pi_\sigma$, $\Lambda = \{\I-\Pi_\sigma,c\Pi_\sigma,(1-c)\Pi_\sigma\}$ gives $\alpha(\Lambda) \leq \epsilon $ and $\beta(\Lambda) = 0$ for $0<c\leq \frac{\epsilon (1-\tr\lr{\Pi_\sigma\rho})}{(1-\epsilon)\tr\lr{\Pi_\sigma\rho}}$, thus achieving the minimum error. We now find the set of all error-minimizing measurements, provide remarks on its relation to USD and postselected symmetric hypothesis testing, and present a method for constructing an arbitrary measurement from this set. We also evaluate acceptance for an arbitrary measurement in this set and maximize it over the set. We observe that acceptance for asymmetric testing is greater than that in symmetric hypothesis testing.

\subsection{The set of all error-minimizing measurements}
In the next theorem, we find the set of all error-minimizing measurements as the union of two sets,  $\mathcal{E}_a^1(\rho,\sigma,\epsilon)$ and $\mathcal{E}_a^2(\rho,\sigma)$. An arbitrary measurement $\Lambda$ must belong to one of these sets to ensure $\alpha(\Lambda)\leq\epsilon$ and $\beta(\Lambda)=0$.

\begin{theorem} \label{lem: slr_lem} The set of all error-minimizing measurements for asymmetric PSD of two states $\rho$ and $\sigma$ with $\Pi_\rho\neq\not> \not< \Pi_\sigma$ is $\mathcal{E}_a(\rho,\sigma,\epsilon)=\mathcal{E}_a^1(\rho,\sigma,\epsilon)\cup\mathcal{E}_a^2(\rho,\sigma),\text{ where }$
	\begin{gather*}
		\mathcal{E}_a^1(\rho,\sigma,\epsilon)=\left\{\Lambda:
		\frac{\tr(\Ls\rho)}{\tr(\Lr\rho)}\leq\frac{\epsilon}{1-\epsilon},\Lr\in\mathcal{P}(\I-\Pi_\sigma),\quad\right.\\
		\qquad\Ls\in\mathcal{P}(\hilbert),\tr(\Ls\rho)\neq0,\tr(\Ls\sigma)\neq0,\Lr+\Ls\leq\I\Big\},\\
		\text{and }\mathcal{E}_a^2(\rho,\sigma) = \left\{\Lambda:
		\Lr\in\mathcal{P}(\I-\Pi_\sigma),\tr\lr{\Lr\rho}\neq0,\ \qquad\right.\\
		\quad\qquad\qquad\left.\Ls\in\mathcal{P}(\I-\Pi_\rho),{\tr(\Ls\sigma)}\neq0,\Lr+\Ls\leq\I\right\}.	
	\end{gather*}
	\begin{proof} A measurement $\Lambda$ minimizes the error iff
		\begin{gather}
			\alpha(\Lambda)\leq\epsilon, \beta(\Lambda)=0, \Lr\geq0,\Ls\geq0,\Lr+\Ls\leq\I. \label{eq: theFirst}
		\end{gather} 
		From \eqref{eq: defAlpha}, for error minimization, we require $\alpha(\Lambda)\leq\epsilon\Leftrightarrow\frac{\tr(\Lambda_\sigma\rho)}{\tr(\Lr\rho)+\tr(\Lambda_\sigma\rho)}\leq{\epsilon}$, which can be split by taking $\tr(\Lr\rho)=0$ and $\tr(\Lr\rho)\not = 0$ separately, resulting in  $$\left\{\frac{\tr(\Ls\rho)}{\tr(\Lr\rho)}\leq\frac{\epsilon}{1-\epsilon},\tr(\Ls\rho)\neq0\right\} \text{ or }
		\left\{
		\begin{aligned}
			\tr(\Ls\rho)&=0,\\\tr(\Lr\rho)&\neq 0\end{aligned}
		\right\}.$$
		Further, $\ds  \beta(\Lambda)=0\Leftrightarrow \tr(\Lambda_\rho\sigma) =0, \tr(\Lambda_\sigma\sigma)\neq0$. Substituting the above equivalent conditions for $\alpha(\Lambda)$ and $\beta(\Lambda)$ in \eqref{eq: theFirst}, we get
		\begin{align*}
			&\alpha(\Lambda)\leq\epsilon, \beta(\Lambda)=0, \Lr\geq0,\Ls\geq0,\Lr+\Ls\leq\I\\
			&\Leftrightarrow\frac{\tr(\Lambda_\sigma\rho)}{\tr(\Lr\rho)+\tr(\Lambda_\sigma\rho)}\leq{\epsilon},\tr(\Lambda_\rho\sigma) =0, \tr(\Lambda_\sigma\sigma)\neq0, \\
			&\qquad \qquad\Lr\geq0,\Ls\geq0,\Lr+\Ls\leq\I\\
			&\stackrel{(a)}{\Leftrightarrow}
			\begin{cases}
				\frac{\tr(\Ls\rho)}{\tr(\Lr\rho)}\leq\frac{\epsilon}{1-\epsilon},\tr(\Ls\rho)\neq0,\tr(\Lambda_\rho\sigma)=0,\\
				\qquad \tr(\Ls\sigma)\neq0, \Lr\geq0,\Ls\geq0,\Lr+\Ls\leq\I \quad \text{OR}\\
				\tr(\Ls\rho)=0,\tr(\Lr\rho)\neq 0,\tr(\Lambda_\rho\sigma)=0,\\
				\qquad \tr(\Lambda_\sigma\sigma)\neq0, \Lr\geq0,\Ls\geq0,\Lr+\Ls\leq\I		
			\end{cases} \\
			&\stackrel{(b)}{\Leftrightarrow}
			\begin{cases}
				\frac{\tr(\Ls\rho)}{\tr(\Lr\rho)}\leq\frac{\epsilon}{1-\epsilon},\Lr\in\mathcal{P}(\I-\Pi_\sigma),\Ls\in\mathcal{P}(\hilbert),\\\qquad \tr(\Ls\rho)\neq0,\tr(\Ls\sigma)\neq0,\Lr+\Ls\leq\I\quad \text{OR}\\
				\Lr\in\mathcal{P}(\I-\Pi_\sigma),\tr\lr{\Lr\rho}\neq0,\Ls\in\mathcal{P}(\I-\Pi_\rho),\\\qquad {\tr(\Ls\sigma)}\neq0,\Lr+\Ls\leq\I.		
			\end{cases}
		\end{align*}
		$(b)$ follows from ${\tr(\Gamma\nu)}=0,\Gamma\geq0\Leftrightarrow\Gamma\in\mathcal{P}(\I-\Pi_\nu)$, which follows from Lemma \ref{lem: nullState} in Appendix \ref{sec: genProj}. On writing all measurements that satisfy these two conditions as $\mathcal{E}_a^1(\rho,\sigma,\epsilon)$ and $\mathcal{E}_a^2(\rho,\sigma)$ respectively, we obtain the desired result.
	\end{proof}
\end{theorem}

\begin{remark} \label{rem: moreAsymThanUSD}
	Note that $\mathcal{E}_a^1(\rho,\sigma,\epsilon)$ depends on $\epsilon$, whereas $\mathcal{E}_a^2(\rho,\sigma)$ depends only on the projectors $\Pi_\rho$ and $\Pi_\sigma$ and not on $\epsilon$. Moreover, $\mathcal{E}_a^2(\rho,\sigma)$ contains all measurements for which $\alpha(\Lambda)=0$ and $\beta(\Lambda)=0$, i.e., both errors are 0; thus, it contains all USD measurements. Therefore, the error minimizing measurement set $\mathcal{E}_a(\rho,\sigma,\epsilon)$ includes all measurements from $\mathcal{E}_a^1(\rho,\sigma,\epsilon)$ together with the USD measurements in $\mathcal{E}_a^2(\rho,\sigma)$. Hence, postselected asymmetric hypothesis testing can be considered a generalization of USD when $\Pi_\rho\neq\not>\not<\Pi_\sigma$. 
\end{remark}

\begin{remark} \label{rem: moreAsymThanSym}
	From Remark \ref{rem: moreAsymThanUSD}, postselected asymmetric hypothesis testing can be considered a generalization of USD. In postselected symmetric hypothesis testing, when $\Pi_\rho\neq\not>\not<\Pi_\sigma$, the set of error-minimizing measurements contains the 2-sided USD measurement given by $\mathcal{E}_s^3(\rho,\sigma)$ in \cite{gupta2024error}. We therefore expect higher acceptance in the asymmetric case than in the symmetric case. Later, in Remarks \ref{rem: lowerBoundSymmtricRho} and \ref{rem: lowerBoundSymmtricSgm}, we will see that the postselected asymmetric case yields higher acceptance than the symmetric case.
\end{remark}


\begin{remark} \label{rem: limitingUSD} 
	Using $\Lr+\Ls\leq \I$, it follows that $\tr((\Lr+\Ls)\rho)\leq\tr(\rho)=1$. Further, any measurement in $\mathcal{E}_a^1(\rho,\sigma,\epsilon)$ satisfies $\ds \frac{\tr(\Ls\rho)}{\tr((\Lr+\Ls)\rho)}\leq\epsilon$, and so $\tr(\Ls\rho)\leq\epsilon$. Hence, as $\epsilon\to 0$, we get $\tr(\Ls\rho)\to 0$. But, measurements with $\tr(\Ls\rho)=0$ are considered separately in $\mathcal{E}_a^2(\rho,\sigma)$. Recall from Remark \ref{rem: moreAsymThanUSD} that $\mathcal{E}_a^2(\rho,\sigma)$ contains USD measurements, so for $\epsilon$ small enough, error-minimizing measurements have both type-1 and type-2 error close to zero, thus behaving like USD measurements. Therefore, as $\epsilon\to 0$, the maximum acceptance over $\mathcal{E}_a(\rho,\sigma,\epsilon)$ matches the maximum over $\mathcal{E}_a^2(\rho,\sigma)$. 
\end{remark}

Now, the following two lemmas state the two subsets $\mathcal{E}_a^1(\rho,\sigma,\epsilon)$ and $\mathcal{E}_a^2(\rho,\sigma)$ of error-minimizing measurements.

\begin{lemma} \label{lem: paraAsymNeq1} $\mathcal{E}_a^1(\rho,\sigma,\epsilon)$ is
	\begin{align*}
		&\mathcal{E}_a^1(\rho,\sigma,\epsilon)=\Bigg\{\Lambda:\Lr= \ \frac{c_1c_r\psi_\rho}{\tr\lr{\psi_\rho\rho}},\psi_\rho\in\mathcal{P}(\I-\Pi_\sigma),\\
		&\qquad\quad\Ls=\frac{c_1(1-c_r)\psi_\sigma}{\tr\lr{\psi_\sigma\rho}},\psi_\sigma\in\mathcal{P}(\hilbert),\tr\lr{\psi_\sigma\sigma}\neq0,\\
		&\quad 1-\epsilon\leq c_r<1,0<c_1\leq\left\|\frac{c_r\psi_\rho}{\tr\lr{\psi_\rho\rho}}+\frac{(1-c_r)\psi_\sigma}{\tr\lr{\psi_\sigma\rho}}\right\|_{\infty}^{-1}\Bigg\}.
	\end{align*}
	\begin{proof} Following the definition of $\mathcal{E}_a^1(\rho,\sigma,\epsilon)$ in Theorem \ref{lem: slr_lem}, we can write an arbitrary element in the set as
		\begin{align*}
			&\Lr\in\mathcal{P}(\I-\Pi_\sigma),\Ls\in\mathcal{P}(\hilbert)\Leftrightarrow\Lr=c_\rho\psi_\rho,\psi_\rho\in\mathcal{P}(\I-\Pi_\sigma),\\
			&\hspace*{3cm}\Ls=c_\sigma\psi_\sigma,\psi_\sigma\in\mathcal{P}(\hilbert),c_\rho>0,c_\sigma>0.
		\end{align*}
		Additionally, putting the condition $\ds {\tr(\Lambda_\sigma\rho)}\leq\frac{\epsilon}{1-\epsilon}{\tr(\Lr\rho)}$, we get $\ds{c_\sigma\tr(\psi_\sigma\rho)}\leq\frac{\epsilon}{1-\epsilon}{c_\rho\tr(\psi_\rho\rho)}$. Taking $c_1$ and $c_r$ such that $\ds c_\rho=\frac{c_1c_r}{\tr(\psi_\rho\rho)}$ and $\ds c_\sigma=\frac{c_1(1-c_r)}{\tr(\psi_\sigma\rho)}$, we get the condition on $c_r$ as $c_r\geq1-\epsilon$. Hence, we get the parameterization as
		\begin{align}
			&{\tr(\Ls\rho)}\leq\frac{\epsilon}{1-\epsilon}{\tr(\Lr\rho)},\Lr\in\mathcal{P}(\I-\Pi_\sigma),\Ls\in\mathcal{P}(\hilbert)\nonumber \\
			&\Leftrightarrow \Lr=\frac{c_1c_r\psi_\rho}{\tr\lr{\psi_\rho\rho}},\psi_\rho\in\mathcal{P}(\I-\Pi_\sigma),
			\Ls=\frac{c_1(1-c_r)\psi_\sigma}{\tr\lr{\psi_\sigma\rho}},\nonumber\\
			&\qquad \qquad \psi_\sigma\in\mathcal{P}(\hilbert),1-\epsilon\leq c_r<1, c\geq 0.\label{eq: srl_part1}
		\end{align}
		With this parameterization, on further considering the constraint $\Lr+\Ls\leq\I$, we obtain the condition on $c_1$ as
		\begin{align}
			c_1\leq\left\|\frac{c_r\psi_\rho}{\tr\lr{\psi_\rho\rho}}+\frac{(1-c_r)\psi_\sigma}{\tr\lr{\psi_\sigma\rho}}\right\|_{\infty}^{-1}.\label{eq: srl_part2}
		\end{align}
		Writing conditions from the \eqref{eq: srl_part1} and \eqref{eq: srl_part2}, along with $\tr\lr{\Ls\sigma}\neq 0$ sets, we obtain the statement of the theorem.
	\end{proof}
\end{lemma}

\begin{lemma} \label{lem: paraAsymNeq2} $\mathcal{E}_a^2(\rho,\sigma)$ is 
	\begin{align*}
		&\mathcal{E}_a^2(\rho,\sigma)=\Bigg\{\Lambda:\Lr= \ \frac{c_2c_s\psi_\rho}{\tr\lr{\psi_\rho\rho}},\psi_\rho\in\mathcal{P}(\I-\Pi_\sigma),\\& \qquad\qquad\quad	\Ls=\frac{c_2(1-c_s)\psi_\sigma}{\tr\lr{\psi_\sigma\sigma}},\psi_\sigma\in\mathcal{P}(\I-\Pi_\rho),\\
		&\quad 0< c_s<1,0<c_2\leq\left\|\frac{c_s\psi_\rho}{\tr\lr{\psi_\rho\rho}}+\frac{(1-c_s)\psi_\sigma}{\tr\lr{\psi_\sigma\sigma}}\right\|_{\infty}^{-1}\Bigg\}.
	\end{align*}
\begin{proof} The proof follows similar to the proof of Lemma \ref{lem: paraAsymNeq1}.
\end{proof}
\end{lemma}
These parameters uniquely characterize any error-minimizing measurement. We find acceptance for an arbitrary error-minimizing measurement in terms of these parameters.

\subsection{Constructing an arbitrary error minimizing measurement}
The previous two lemmas indicate how to construct an arbitrary error-minimizing measurement from the respective sets. We now present steps to construct a measurement from subset $\mathcal{E}_a^1(\rho,\sigma,\epsilon)$ as follows.
\begin{enumerate}
	\item Pick any $\ds 1-\epsilon\leq c_r<1,\psi_\rho\in\mathcal{P}(\I-\Pi_\sigma),\psi_\sigma\in\mathcal{P}(\hilbert),$ such that $\tr\lr{\psi_\sigma\sigma}\neq0$. $\tr\lr{\psi_\sigma\sigma}\neq0$ is ensured by choosing $\psi_\sigma$ such that, for at least one of the eigenvectors $|e\rangle$, $\Pi_\sigma |e\rangle\neq0$.
	\item Pick any $\ds 0<c_1\leq\left\|\frac{c_r\psi_\rho}{\tr\lr{\psi_\rho\rho}}+\frac{(1-c_r)\psi_\sigma}{\tr\lr{\psi_\sigma\rho}}\right\|_{\infty}^{-1}$.
	\item Take $\ds \Lr=\frac{c_1c_r\psi_\rho}{\tr\lr{\psi_\rho\rho}},\Ls=\frac{c_1(1-c_r)\psi_\sigma}{\tr\lr{\psi_\sigma\rho}}$.
	\item The measurement is $\{\Lr,\Ls,\I-\Lr-\Ls\}$.
\end{enumerate}
Similarly, the steps to construct a measurement from subset $\mathcal{E}_a^2(\rho,\sigma)$ can be obtained.
%

\subsection{Acceptance and the maximum acceptance}
\begin{theorem}[Acceptance for an arbitrary error minimizing measurement] \label{thm: acceAsymMin}	
	 \textbf{Part A:} For a measurement from $\mathcal{E}_a^1(\rho,\sigma,\epsilon)$, expressed in terms of the parameters as given in Lemma \ref{lem: paraAsymNeq1}, the state wise acceptances are given as $A_\rho(\Lambda)=c_1\text{ and } A_\sigma(\Lambda)=c_1(1-c_r)\frac{\tr\lr{\psi_\sigma\sigma}}{\tr\lr{\psi_\sigma\rho}}.$

\noindent	  \textbf{Part B:} For a measurement from $\mathcal{E}_a^2(\rho,\sigma)$, expressed in terms of the parameters as given in Lemma \ref{lem: paraAsymNeq2}, the state wise acceptances are given as $	 	A_\rho(\Lambda)=c_2c_s \text{ and }A_\sigma(\Lambda)=c_2(1-c_s).
$
	\begin{proof}
		From Lemma \ref{lem: paraAsymNeq1},
			$\ds \Lr=\frac{c_1c_r\psi_\rho}{\tr\lr{\psi_\rho\rho}}, \Ls=\frac{c_1(1-c_r)\psi_\sigma}{\tr\lr{\psi_\sigma\rho}}$,
		with $\psi_\rho\in\mathcal{P}(\I-\Pi_\sigma),\psi_\sigma\in\mathcal{P}(\hilbert)$. Using Lemma \ref{lem: nullState} in Appendix \ref{sec: genProj}, we get $\psi_\rho\in\mathcal{P}(\I-\Pi_\sigma)\Rightarrow \tr\lr{\Lr\sigma}=0$, thus $\ds \Lr=\frac{c_1c_r\psi_\rho}{\tr\lr{\psi_\rho\rho}}, \psi_\rho\in\mathcal{P}(\I-\Pi_\sigma) \Rightarrow \tr\lr{\Lr\rho}=c_1c_r, \tr\lr{\Lr\sigma}=0$. Similarly, $\ds 
		\Ls=\frac{c_1(1-c_r)\psi_\sigma}{\tr\lr{\psi_\sigma\rho}}, \psi_\sigma\in\mathcal{P}(\hilbert) $ 
		\begin{gather}
			\Rightarrow \tr\lr{\Ls\rho}=c_1(1-c_r),\tr\lr{\Ls\sigma}=c_1(1-c_r)\frac{\tr\lr{\psi_\sigma\sigma}}{\tr\lr{\psi_\sigma\rho}}.\nonumber
		\end{gather}
		Hence, we obtain $A_\rho(\Lambda)=c_1c_r+c_1(1-c_r)=c$ and $\ds A_\sigma(\Lambda)=c_1(1-c_r)\frac{\tr\lr{\psi_\sigma\sigma}}{\tr\lr{\psi_\sigma\rho}}$. \textit{Part B} can be proved similarly.
	\end{proof}
\end{theorem}

We now calculate the maximum acceptance for the states $\rho$ and $\sigma$, in the next two theorems. We discuss the comparison with the symmetric case in the remarks that follow.

\begin{theorem} \label{thm: maxAcceptanceNeqRho}
	The maximum acceptance for the state $\rho$, $\ds A_\rho^{a}=\min\lr{1, \frac{1-\tr\lr{\Pi_\sigma\rho}}{1-\epsilon}}$. It is attained at $\Lr=\Pi_{\rho+\sigma}-\Pi_{\sigma}$ and $\Ls=\min\lr{\frac{\epsilon}{1-\epsilon}\frac{1-\tr\lr{\Pi_\sigma\rho}}{\tr\lr{\Pi_\sigma\rho}},1}\Pi_\sigma$.
	\begin{proof}
		Proof is given in Appendix \ref{proof: maxAcceptanceNeqRho}.
	\end{proof}
\end{theorem}

\begin{remark} \label{rem: lowerBoundSymmtricRho}
	Note that 
	\begin{align*}
		A_{\rho}^a=\min\lr{1, \frac{1-\tr\lr{\Pi_\sigma\rho}}{1-\epsilon}} \geq \min\lr{1, {1-\tr\lr{\Pi_\sigma\rho}}}.
	\end{align*}
	Hence, $A_{\rho}^a\geq 1-\tr(\Pi_\sigma\rho)$. In \cite{gupta2024error}, it was shown that $1-\tr(\Pi_\sigma\rho)$ is the maximum acceptance for state $\rho$ in the symmetric case. Therefore, the maximum acceptance for state $\rho$ in the asymmetric case is higher than in the symmetric case. This further justifies Remark \ref{rem: moreAsymThanSym}, since postselected asymmetric hypothesis testing is more general than symmetric testing when discriminating states with unequal support. Being more general gives a larger measurements set, thus leading to a higher maximum acceptance.
\end{remark}

\begin{theorem} \label{thm: maxAcceptanceNeqSigma}
	The maximum acceptance for the state $\sigma$, $A_\sigma^a$
	\begin{gather*}
		=\max_{ \substack{  \psi_\rho\in\cs(\Pi_{\rho+\sigma}-\Pi_\sigma),\\\psi_\sigma\in\cs(\Pi_{\rho+\sigma})}}\frac{\tr\lr{\psi_\sigma\sigma}}{\tr\lr{\psi_\sigma\rho}}\left\|\frac{1-\epsilon}{\epsilon}\frac{\psi_\rho}{\tr\lr{\psi_\rho\rho}}+\frac{\psi_\sigma}{\tr\lr{\psi_\sigma\rho}}\right\|_{\infty}^{-1}.
	\end{gather*}		
	Note that $A_\sigma^a  \geq 1-\tr\lr{\Pi_\rho\sigma}$. Further, $A_\sigma^a = 1$ if $\epsilon \geq \tr\lr{\Pi_\sigma\rho}$.
	\begin{proof}
		The proof follows similar to the proof of Theorem \ref{thm: maxAcceptanceNeqRho}. Note that $A_\sigma^a\leq 1$, and for $\epsilon \geq \tr\lr{\Pi_\sigma\rho}$, $A_\sigma^a=1$ is obtained at $(\psi_\rho,\psi_\sigma) = (\Pi_{\rho+\sigma}-\Pi_\sigma,\Pi_\sigma)$. The second inequality, i.e., $A_\sigma^a  \geq 1-\tr\lr{\Pi_\rho\sigma}$ follows from ignoring first term inside norm in the expression of $A_\sigma^a$ and following method in the proof of Theorem \ref{thm: maxAcceptanceNeqRho}.
	\end{proof}
\end{theorem}

\begin{remark} \label{rem: lowerBoundSymmtricSgm}
	From Theorem \ref{thm: maxAcceptanceNeqSigma}, it follows that $A_\sigma^{a}\geq 1-\tr\lr{\Pi_\rho\sigma}$. In \cite{gupta2024error}, it was shown that $1-\tr(\Pi_\rho\sigma)$ is the maximum acceptance for state $\sigma$ in the symmetric case. So, the maximum acceptance for state $\sigma$ in the asymmetric case is higher than that in the symmetric case. This also justifies the observation in Remark \ref{rem: moreAsymThanSym}, that postselected asymmetric hypothesis testing is more general than symmetric when discriminating states with unequal support. Being more general gives a larger measurements set, thus leading to a higher maximum acceptance.
\end{remark}

\begin{remark} \label{rem: accTakesVallueOne} 
	From Theorem \ref{thm: maxAcceptanceNeqRho} and Theorem \ref{thm: maxAcceptanceNeqSigma}, we see that the maximum acceptance for both $\rho$ and $\sigma$ is 1 whenever $\epsilon \geq \tr\lr{\Pi_\sigma\rho}$. Thus, in this case, to achieve the minimum postselected asymmetric error, rejecting the test is not required. Intuitively, for large $\epsilon$, there is greater flexibility in choosing $\Lr$ and $\Ls$. Specifically, for any $\epsilon\geq \tr\lr{\Pi_\sigma\rho}$, the POVM $\{I-\Pi_\sigma,\Pi_\sigma,0\}$ satisfies $\alpha(\Lambda)\leq \epsilon$ and $\beta(\Lambda)=0$. Therefore, $\{I-\Pi_\sigma,\Pi_\sigma,0\}$ always minimizes the error for any $\epsilon\geq \tr\lr{\Pi_\sigma\rho}$.
\end{remark}

This completes the discussion for case $\Pi_\rho\neq\not>\not<\Pi_\sigma$. Now we discuss the case $\Pi_\rho>\Pi_\sigma$ in the next section. 

\section{The Case: $\Pi_\rho>\Pi_\sigma$}\label{subsec: rgs}

For this case, we have shown in Section \ref{sec: system} that $\Lambda = \{\I-\Pi_\sigma,c\Pi_\sigma,(1-c)\Pi_\sigma\}$ gives $\alpha(\Lambda) \leq \epsilon$ and $\beta(\Lambda) = 0$ for $0<c\leq \frac{\epsilon (1-\tr\lr{\Pi_\sigma\rho})}{(1-\epsilon)\tr\lr{\Pi_\sigma\rho}}$, thus achieving the minimum error, as in the previous section. We now aim to find the set of all error-minimizing measurements and maximize state-wise acceptance over this set. The approach is identical to that of the previous section. Hence, we restrict this section to stating results, highlighting key differences, and referring to that section for the proofs.

The first key difference appears in deriving the set of all error-minimizing measurements $\mathcal{E}_a(\rho,\sigma,\epsilon)$. In the previous section, we obtained $\mathcal{E}_a(\rho,\sigma,\epsilon)=\mathcal{E}_a^1(\rho,\sigma,\epsilon)\cup\mathcal{E}_a^2(\rho,\sigma)$. Following the same method, we now get $\mathcal{E}_a(\rho,\sigma,\epsilon)=\mathcal{E}_a^1(\rho,\sigma,\epsilon)$. Thus, $\mathcal{E}_a^2(\rho,\sigma)$ does not appear. We can show that $\mathcal{E}_a^2(\rho,\sigma)$ is empty if $\Pi_\rho>\Pi_\sigma$ by using the following lemma.

\begin{lemma} \label{lem: noOperator}
	If $\Pi_\rho>\Pi_\sigma$, no operator $\Gamma\in\mathcal{P}(\hilbert)$ exists such that
	$\Gamma\in\mathcal{P}(\I-\Pi_\rho) \text{ and }\tr\lr{\Gamma\sigma} \not= 0 \text{ hold simultaneously.}$
\begin{proof}
	Consider $\Gamma \in \mathcal{P}(\I-\Pi_\rho)$. Then, using $\Pi_\rho>\Pi_\sigma$, it follows that $\Gamma \in \mathcal{P}(\I-\Pi_\sigma)$. So, we also get $\tr\lr{\Gamma\sigma} = 0$. Hence proved.
\end{proof}
\end{lemma}
We now present the set of all error minimizing measurements in the following theorem.

\begin{theorem} \label{lem: sr_lem} The set of all error-minimizing measurements for asymmetric PSD of two states $\rho$ and $\sigma$ with $\Pi_\rho > \Pi_\sigma$ is $\mathcal{E}_a(\rho,\sigma,\epsilon)=\mathcal{E}_a^1(\rho,\sigma,\epsilon)$. Here,  $\mathcal{E}_a^1(\rho,\sigma,\epsilon)$ is from Theorem \ref{lem: slr_lem}.
	\begin{proof} The proof follows similar to the proof of Theorem \ref{lem: slr_lem}. The only difference we do not get $\mathcal{E}_a^2(\rho,\sigma)$ in this case. Note that $\Ls$ of $\mathcal{E}_a^2(\rho,\sigma)$ requires $\Ls \in \mathcal{P}(\I-\Pi_\rho)$ and $\tr\lr{\Ls\sigma} \neq 0$. Lemma \ref{lem: noOperator} states that such a $\Ls$ cannot exist and hence $\mathcal{E}_a^2(\rho,\sigma)$ is an empty set. Hence, we only get $\mathcal{E}_a^1(\rho,\sigma,\epsilon)$.
	\end{proof}
\end{theorem}

The parametric form of measurements in $\mathcal{E}_a^1(\rho,\sigma,\epsilon)$, the construction of an arbitrary measurement from this set, and the acceptance for any measurement in this set are the same as in the previous section. We therefore skip these results and state the maximum acceptance for the states $\rho$ and $\sigma$ in the next theorem.

\begin{theorem} \label{thm: maxAcceptanceGr}
	The maximum acceptance for the state $\rho$, $\ds A_\rho^{a}=\min\lr{1, \frac{1-\tr\lr{\Pi_\sigma\rho}}{1-\epsilon}}$. It is attained at $\Lr=\Pi_{\rho}-\Pi_{\sigma}, \Ls=\min\lr{\frac{\epsilon}{1-\epsilon}\frac{1-\tr\lr{\Pi_\sigma\rho}}{\tr\lr{\Pi_\sigma\rho}},1}\Pi_\sigma$. The maximum acceptance for the state $\sigma$, $A_\sigma^a$
	\begin{gather*}
		=\max_{ \substack{  \psi_\rho\in\cs(\Pi_{\rho+\sigma}-\Pi_\sigma),\\\psi_\sigma\in\cs(\Pi_{\rho+\sigma})}}\frac{\tr\lr{\psi_\sigma\sigma}}{\tr\lr{\psi_\sigma\rho}}\left\|\frac{1-\epsilon}{\epsilon}\frac{\psi_\rho}{\tr\lr{\psi_\rho\rho}}+\frac{\psi_\sigma}{\tr\lr{\psi_\sigma\rho}}\right\|_{\infty}^{-1}.
	\end{gather*}		
	Note that $A_\sigma^a = 1$ if $\epsilon \geq \tr\lr{\Pi_\sigma\rho}$.
	\begin{proof}
		The proof follows similar to the proof of Theorem \ref{thm: maxAcceptanceNeqRho} and \ref{thm: maxAcceptanceNeqSigma}. In addition, we can simplify $\Pi_{\rho+\sigma} = \Pi_\rho$ for the case $\Pi_\rho>\Pi_\sigma$ considered in this section.
	\end{proof}
\end{theorem}

We conclude by noting that the observations in Remark \ref{rem: lowerBoundSymmtricRho}, Remark \ref{rem: lowerBoundSymmtricSgm}, and Remark \ref{rem: accTakesVallueOne} from Section \ref{sec: nequalSupp} also hold when $\Pi_\rho>\Pi_\sigma$, i.e., for the maximum acceptance in this section. 

\vspace*{2mm}

\textbf{A note for the case $\Pi_\rho<\Pi_\sigma$:} We mentioned in Subsection \ref{subsec: cases} that we omit this case in this work due to space constraints. We mentioned that $\beta(\Lambda)$ cannot be $0$, but it can be made arbitrarily close to $0$. This case can be approached by considering $\Lambda$ such that $\alpha(\Lambda)\leq \epsilon$ and $\beta(\Lambda)\leq \delta$. For such $\Lambda$, bounding $A_\rho(\Lambda)$ and $A_\sigma(\Lambda)$ in terms of $\delta$, taking $\delta\to 0$, and then showing that a sequence of measurements attains the bound, gives $A_\rho^a \approx 0$ and $A_\sigma^a \approx 1-\tr\lr{\Pi_\rho\sigma}$.

We now summarize the results and outline directions for future work in the next section. 


%


\section{Conclusion}
\label{sec:conclusion}

Error minimization in postselected discrimination is a relatively new paradigm in the literature. We found all error-minimizing measurements for asymmetric hypothesis testing, provided a method to construct them in terms of free parameters, and evaluated their acceptance. We also derived the maximum acceptance for these measurements. We note that, unless a specific type-1 error bound $\epsilon$ and commutating states $\rho,\sigma$ are considered, all error-minimizing measurements have acceptance less than 1, thereby declaring a test failure with nonzero probability. In remarks, we explain how postselected asymmetric testing relates to symmetric testing or USD. We also note that the results for acceptance in postselected symmetric hypothesis testing and USD can almost always be derived from the results obtained here for postselected asymmetric hypothesis testing.

As we saw, the maximum acceptance is usually less than one. If higher acceptance is desired, the error increases. This motivates studying the trade-off between minimum error and acceptance. More precisely, the interesting question to explore is what the minimum error for measurements with a given lower bound on acceptance is. This problem may have a specific application in adaptive sequential hypothesis testing. It will also be interesting to analyze a metric such as acceptance for postselected communication \cite{ji2023postselected}. Further, our analysis was restricted to discriminating states, while this problem can be directly generalized to discriminating channels along similar lines. Overall, this paper completes acceptance characterization for error-minimizing measurements in one-shot cases while opening several directions for future research.


\appendices

\section{Generalized form of operator given the projector} \label{sec: genProj}
This section restates results from \cite[Appendix B]{gupta2024error}. For lack of space, we skip the proof and refer readers to the paper \cite{gupta2024error}.

\begin{lem} \label{lem: nullState} For any $\zeta\in\mathcal{P}(\hilbert)$ and $\nu\in\mathcal{P}(\hilbert)$, the following four are equivalent: \\
	$(\mathrm{1}) \tr\lr{\zeta\nu}=0 \hspace*{14.3mm} (\mathrm{2})  \ \Pi_\nu\zeta=\zeta\Pi_\nu=0 \\ (\mathrm{3}) \  \zeta\in\mathcal{P}(\I-\Pi_\nu) \ \qquad (\mathrm{4}) \ \Pi_\nu\zeta\Pi_\nu=0 .$
\end{lem}

%
%
%
%
%

\begin{thm} \label{lem: genMainProj}
	Given $\Pi, \nu\in\mathcal{P}(\hilbert), \Pi\Pi_\nu=\Pi$, then the following are equivalent: \\
	$(\mathrm{1}) \ \nu^{1/2}\zeta\nu^{1/2}\in\mathcal{P}(\Pi) \qquad (\mathrm{2}) \ \Pi_\nu\zeta\Pi_\nu\in\mathcal{P}(\proj) \\ (\mathrm{3}) \  \zeta\in\mathcal{P}(\I-\Pi_\nu+\proj), \hspace*{1cm}$ 
	where $\proj=\Pi_{\nu^{-1/2}\Pi\nu^{-1/2}}$.
\end{thm}

\begin{thm}\label{thm: projSubSet} For any $\sigma\in\mathcal{P}(\hilbert)$ and projector $\proj$ such that $\proj\Pi_\sigma=\proj$ then,
	\begin{enumerate}[label={$(\mathrm{\arabic*})$}]
		\item $\zeta\in\mathcal{P}(\proj)\Rightarrow\zeta\in\mathcal{P}(\I-\Pi_\sigma+\proj)$\\ \hspace*{1cm} and so $\mathcal{P}(\proj)\subseteq\mathcal{P}(\I-\Pi_\sigma+\proj)$.
		\item $\zeta\in\mathcal{P}(\I-\Pi_\sigma+\proj)\Rightarrow\Pi_\sigma\zeta\Pi_\sigma\in\mathcal{P}(\proj)$\\ \hspace*{1cm}  and so $\{\Pi_\sigma\zeta\Pi_\sigma:\zeta\in \mathcal{P}(\I-\Pi_\sigma+\proj)\}\subseteq\mathcal{P}(\proj)$.
	\end{enumerate}
\end{thm}

\section{Proof of Lemma \ref{lem: equivalence}} \label{sec: proofOfLemma1}
$\mathrm{1)}\Leftrightarrow\mathrm{2)}\Leftrightarrow\mathrm{3)}$ is proved in \cite[Lemma 4]{gupta2023characterizing}. We will show the equivalence of the remaining statements.
	
	\noindent\textbf{3) $\Leftrightarrow$ \ 4)\ :} Substituting $\zeta=\Lr$ and $\nu=\sigma$ in Theorem \ref{lem: genMainProj} from Appendix \ref{sec: genProj}, we get
	\begin{gather}
		\displaystyle{\sigma^{1/2}\Lambda_{\rho}\sigma^{1/2}} \in\mathcal{P}(\Tau^{\max})\Leftrightarrow \displaystyle\Lambda_{\rho} \in \cp(\I-\Pi_\sigma+\proj^{\max}). \label{eq: equiRhoSet}
		\intertext{Similarly, substituting $\zeta=\Ls$ and $\nu=\sigma$ in Theorem \ref{lem: genMainProj} from Appendix \ref{sec: genProj}, we get}
		\displaystyle{\sigma^{1/2}\Lambda_{\sigma}\sigma^{1/2}}\in\mathcal{P}(\Tau^{\min})\Leftrightarrow \displaystyle\Lambda_{\sigma} \in \cp(\I-\Pi_\sigma+\proj^{\min}). \label{eq: equiSgmSet}
	\end{gather}	
	3)  $\Leftrightarrow$ \ 4) follows from the equivalences in \eqref{eq: equiRhoSet} and \eqref{eq: equiSgmSet}.
	
	
	\noindent\textbf{4) $\Leftrightarrow$ \ 5) \ :} Note that 
	\begin{gather}
		\Lambda_{\rho} \in \cp(\I-\Pi_\sigma+\proj^{\max}) \Leftrightarrow \Lambda_{\rho}=c_\rho\psi_{\max} \label{eq: lrsPara1}\\
		\Lambda_{\sigma} \in \cp(\I-\Pi_\sigma+\proj^{\min}) \Leftrightarrow \Lambda_{\sigma}=c_\sigma\psi_{\min} \label{eq: lrsPara2}
	\end{gather}
	for some $c_\rho>0,c_\sigma>0$, $\psi_{\max}\in \cs(\I-\Pi_\sigma+\proj^{\max})$ and $\psi_{\min}\in \cs(\I-\Pi_\sigma+\proj^{\min})$. Hence, we get
	\begin{align}
		&\hspace*{-2mm} \frac{\tr(\Lambda_{\sigma} \sigma)}{\tr(\Lambda_{\rho} \sigma)} = \frac{\epsilon}{1-\epsilon}\Omega(\rho,\sigma)\stackrel{(a)}{\Leftrightarrow}\frac{c_\sigma\tr\lr{\psi_{\min}\sigma}}{c_\rho\tr\lr{\psi_{\max}\sigma}} = \frac{\epsilon}{1-\epsilon}\Omega(\rho,\sigma) \nonumber\\
		&\ \stackrel{(b)}{\Leftrightarrow} {c_\sigma}{\tr\lr{\psi_{\min}\sigma}} ={c_\rho}{\tr\lr{\psi_{\max}\sigma}}\frac{\epsilon}{1-\epsilon}\Omega(\rho,\sigma) \nonumber\\
		&\ \stackrel{(c)}{\Leftrightarrow} c_\rho=\frac{c}{\tr\lr{\psi_{\max}\sigma}}, c_\sigma=\frac{c}{\tr\lr{\psi_{\min}\sigma}}\frac{\epsilon}{1-\epsilon}\Omega(\rho,\sigma), \label{eq: crsPara}
	\end{align}
	for some $c>0$. In the above equivalences, $(a)$ can be obtained by substituting $\Lr$ and $\Ls$ from \eqref{eq: lrsPara1} and \eqref{eq: lrsPara2}. $(b)$ follows from taking $\tr\lr{\psi_{\max}\sigma}$ to RHS. $(c)$ is obtained by equating both RHS and LHS to a new constant $c$. On combining \eqref{eq: crsPara} with \eqref{eq: lrsPara1} and \eqref{eq: lrsPara2} respectively, the equivalence $\mathrm{4)} \Leftrightarrow \ \mathrm{5)}$ follows.

\section{Proof of Theorem \ref{lem: genAccAsym}} \label{sec: proofOfTheorem2}
Starting with the parametric form of an arbitrary error-minimizing measurement, we see that
\begin{gather}
	\Lr=c\frac{\psi_{\max}}{\tr\lr{\psi_{\max}\sigma}} \Rightarrow \tr\lr{\Lr\sigma}=c\frac{\tr\lr{\psi_{\max}\sigma}}{\tr\lr{\psi_{\max}\sigma}}=c, \label{eq: lmbdaRs}\\
	\Ls=\frac{c\epsilon\Omega(\rho,\sigma)}{1-\epsilon}\frac{\psi_{\min}}{\tr\lr{\psi_{\min}\sigma}} \Rightarrow \tr\lr{\Ls\sigma}=\frac{c\epsilon\Omega(\rho,\sigma)}{1-\epsilon}. \label{eq: lmbdaSs}
\end{gather}
Further, as noted in Remark \ref{rem: ratio}, for any error-minimizing measurement,  $			\tr\lr{\Lr\rho}=\tr\lr{\Lr\sigma}R_{\max}(\rho,\sigma)\text{ and } \tr\lr{\Ls\rho}=\tr\lr{\Ls\sigma}R_{\min}(\rho,\sigma)$. Hence, we get
\begin{align}
	A_{\rho}(\Lambda)&\stackrel{}{=}\tr\lr{\Lambda_\rho\rho}+\tr\lr{\Lambda_\sigma\rho}\\
	&=\tr\lr{\Lr\sigma}R_{\max}(\rho,\sigma) + \tr\lr{\Ls\sigma}R_{\min}(\rho,\sigma)\\
	&=cR_{\max}(\rho,\sigma)+c\frac{\epsilon}{1-\epsilon}\Omega(\rho,\sigma)R_{\min}(\rho,\sigma)\label{eq: prev_arLbdDerivation}\\
	&=cR_{\max}(\rho,\sigma)+c\frac{\epsilon}{1-\epsilon}R_{\max}(\rho,\sigma). \label{eq: arLbdDerivation}
\end{align}
\eqref{eq: prev_arLbdDerivation} is obtained by substituting $\tr\lr{\Lr\sigma}$ and $\tr\lr{\Ls\sigma}$ from \eqref{eq: lmbdaRs} and \eqref{eq: lmbdaRs}. \eqref{eq: arLbdDerivation} is obtained by using that $R_{\min}(\rho,\sigma) = (R_{\max}(\sigma,\rho))^{-1}$ and substituting $R_{\max}(\rho,\sigma)R_{\max}(\sigma,\rho)=\Omega(\rho,\sigma)$ from \eqref{eq: defOmega}. On taking $cR_{\max}(\rho,\sigma)$ common, we obtain the expression in the theorem. $A_{\sigma}(\Lambda)$ can be derived in a similar way.

\section{Minimizing the max norm}
\label{sec: maxNormMinimization}

This section restates results from \cite[Appendix C]{gupta2024error} in the same order. We suggest that the readers look there for the proof. Lemma \ref{lem: oneAchievableMax} is new, and so, we have included proof.

\begin{lem}\label{lem: singleMin} For any $\sigma\in\mathcal{S}(\hilbert)$ and projector $\proj$ such that $\proj\Pi_\sigma=\proj$ then
	$\ds \min_{\psi\in\mathcal{S}(\I-\Pi_\sigma+\proj)}\left\|\frac{\psi}{\tr\lr{\psi\sigma}}\right\|_{\infty}=\frac{1}{\tr\lr{\proj \sigma}},$	
	with minimum at $\psi={\proj}/{\tr\lr{\proj}}$.
\end{lem}
\begin{lem}\label{lem: doubleMin} For any $\rho,\sigma$ such that $\Pi_\rho=\Pi_\sigma$, $0<c_r<1$,
	\begin{align*}
		\min_{\substack{\psi_{\max}\in\mathcal{S}(\I-\Pi_\sigma+\proj^{\max}),\\\psi_{\min}\in\mathcal{S}(\I-\Pi_\sigma+\proj^{\min})}} &\left\|\frac{c_r\psi_{\max}}{\tr\lr{\psi_{\max}\sigma}}+\frac{(1-c_r)\psi_{\min}}{\tr\lr{\psi_{\min}\sigma}}\right\|_{\infty}\\
		&\hspace*{-1cm}=\lr{\Upsilon_{\Tau^{\max},\Tau^{\min}}\lr{\sigma^{1/2}\Pi_{\proj^{\max}+\proj^{\min}}\sigma^{1/2},c_r}}^{-1}.
	\end{align*}
	Here, for $\Pi_1,\Pi_2$ such that $\tr\lr{\Pi_1\Pi_2}=0$, \ 
	$\Upsilon_{\Pi_1,\Pi_2}(\sigma,r)\isdefinedas\{\max c: c(r\psi_1+(1-r)\psi_2)\leq\sigma : \psi_1\in\mathcal{S}(\Pi_1),\psi_2\in\mathcal{S}(\Pi_2)\}.$ Details on this function is given in given in \cite[Appendix D]{gupta2024error}.
\end{lem}

\begin{lem} \label{lem: oneAchievableMax}
	For $\rho$ and $\sigma$ such that $\Pi_{\rho+\sigma}\neq\Pi_\rho$, 
	\begin{align}
		\ds \max_{\psi_\sigma\in\mathcal{P}(\Pi_{\rho+\sigma}-\Pi_\rho)}\left\|\frac{\psi_\sigma}{\tr\lr{\psi_\sigma\sigma}}\right\|_{\infty}^{-1}=1-\tr\lr{\Pi_\rho\sigma}.\label{eq: theResult}
	\end{align}
	\begin{proof} Note that for any $\nu\in\mathcal{P}(\Pi)$, $\nu\leq \|\nu\|_{\infty}\Pi_\nu\leq \|\nu\|_{\infty}\Pi$. So, we get
		\begin{align}
			\{\nu\in\mathcal{P}(\Pi),\|\nu\|_{\infty}=1\}\subseteq\{\nu\leq\Pi,\|\nu\|_{\infty}=1\}. \label{eq: subsetIneq}
		\end{align}
		Note that $\psi_\sigma$ is in both numerator and denominator on LHS of \eqref{eq: theResult}. Therefore, we can fix the max norm of $\psi_\sigma$ as 1 without affecting the expression. So, we get $$\ds \max_{\psi_\sigma\in\mathcal{P}(\Pi_{\rho+\sigma}-\Pi_\rho)}\left\|\frac{\psi_\sigma}{\tr\lr{\psi_\sigma\sigma}}\right\|_{\infty}^{-1}
		\hspace*{-5mm}=\max_{\substack{\psi_\sigma\in\mathcal{P}(\Pi_{\rho+\sigma}-\Pi_\rho),\\ \left\|\psi_\sigma\right\|_{\infty}=1}}\left\|\frac{\psi_\sigma}{\tr\lr{\psi_\sigma\sigma}}\right\|_{\infty}^{-1}.$$ Now, substituting $\left\|\psi_\sigma\right\|_{\infty}= 1$, we get 
		\begin{align*}
			&\max_{\psi_\sigma\in\mathcal{P}(\Pi_{\rho+\sigma}-\Pi_\rho)}\left\|\frac{\psi_\sigma}{\tr\lr{\psi_\sigma\sigma}}\right\|_{\infty}^{-1}=\max_{\substack{\psi_\sigma\in\mathcal{P}(\Pi_{\rho+\sigma}-\Pi_\rho),\\ \left\|\psi_\sigma\right\|_{\infty}= 1}}{\tr\lr{\psi_\sigma\sigma}}\\
			&\leq\max_{\psi_\sigma\leq \Pi_{\rho+\sigma}-\Pi_\rho, \left\|\psi_\sigma\right\|_{\infty}=1} {\tr\lr{\psi_\sigma\sigma}}=1-\tr\lr{\Pi_\rho\sigma}.
		\end{align*}		
		The inequality is obtained using the subset inequality in \eqref{eq: subsetIneq}. Further, note that the maximum is obtained at $\psi_\sigma=\Pi_{\rho+\sigma}-\Pi_\rho$ and so it is an achievable maximum.
	\end{proof}
\end{lem}

\section{Proof of Theorem \ref{thm: maxAcceptanceNeqRho}}
\label{proof: maxAcceptanceNeqRho}
	\begin{proof} 	
	Recall from Theorem \ref{lem: slr_lem} that $\mathcal{E}_a(\rho,\sigma,\epsilon)=\mathcal{E}_a^1(\rho,\sigma,\epsilon)\cup\mathcal{E}_a^2(\rho,\sigma)$. So, we can write $A_\rho^a=\max(A_\rho^{a,1},A_\rho^{a,2}),$ for $A_\rho^{a,1}=\max_{\Lambda\in \mathcal{E}_a^1(\rho,\sigma,\epsilon)} A_\rho(\Lambda)$ and  $A_\rho^{a,2}=\max_{\Lambda\in \mathcal{E}_a^2(\rho,\sigma)} A_\rho(\Lambda)$. Now, we will find $A_\rho^{a,1}$ and $A_\rho^{a,2}$.
	
	Maximizing $A_\rho(\Lambda)$ over the set $\mathcal{E}_a^1(\rho,\sigma,\epsilon)$, where the $\mathcal{E}_a^1(\rho,\sigma,\epsilon)$ is derived in parameterized form in Lemma \ref{lem: paraAsymNeq1} and $A_\rho(\Lambda)$ for an arbitrary error-minimizing measurement is derived in Theorem \ref{thm: acceAsymMin}, we get $A_\rho^{a,1}=\max_{\Lambda\in \mathcal{E}_a^1(\rho,\sigma,\epsilon)} A_\rho(\Lambda)$
	\begin{align}
		&=\max_{1-\epsilon\leq c_r<1,\psi_\rho\in\cs(\I-\Pi_\sigma),\psi_\sigma\in\cs(\I),c\leq\left\|\frac{c_r\psi_\rho}{\tr\lr{\psi_\rho\rho}}+\frac{(1-c_r)\psi_\sigma}{\tr\lr{\psi_\sigma\rho}}\right\|_{\infty}^{-1}} c\nonumber \\
		&=\max_{ \substack {1-\epsilon\leq c_r<1, \\ \psi_\rho\in\cs(\I-\Pi_\sigma), \psi_\sigma\in\cs(\I)}}\left\|\frac{c_r\psi_\rho}{\tr\lr{\psi_\rho\rho}}+\frac{(1-c_r)\psi_\sigma}{\tr\lr{\psi_\sigma\rho}}\right\|_{\infty}^{-1}\label{eq: ara1fst}.
	\end{align}
		The last step is obtained using the bound on $c$ in the expression. Note that $\mathcal{S}(\Pi_{\rho+\sigma}-\Pi_\sigma)\subseteq \mathcal{S}(\I-\Pi_\sigma)$ and $\mathcal{S}(\Pi_{\rho+\sigma})\subseteq \mathcal{S}(\I)$. We get $A_\rho^{a,1} \geq$
		\begin{align}
		\max_{\substack{1-\epsilon\leq c_r<1,\psi_\sigma\in\cs(\Pi_{\rho+\sigma}),\\ \psi_\rho\in\cs(\Pi_{\rho+\sigma}-\Pi_\sigma)}}\left\|\frac{c_r\psi_\rho}{\tr\lr{\psi_\rho\rho}}+\frac{(1-c_r)\psi_\sigma}{\tr\lr{\psi_\sigma\rho}}\right\|_{\infty}^{-1}. \label{eq: ara1geq}	
		\end{align}
		Using $\|\Pi\psi\Pi\|_{\infty}\leq \|\psi\|_{\infty}$, we get $A_{\rho}^{a,1}$
		\begin{align} 
			&=\max_{\substack {1-\epsilon\leq c_r<1, \\ \psi_\rho\in\cs(\I-\Pi_\sigma), \psi_\sigma\in\cs(\I)}}
			\left\|\frac{c_r\psi_\rho}{\tr\lr{\psi_\rho\rho}}+\frac{(1-c_r)\psi_\sigma}{\tr\lr{\psi_\sigma\rho}}\right\|_{\infty}^{-1} \nonumber \\
			&\leq \max_{1-\epsilon\leq c_r<1, \psi_\rho\in\cs(\I-\Pi_\sigma), \psi_\sigma\in\cs(\I)} \nonumber \\ &\qquad \qquad \left\|\frac{c_r\Pi_{\rho+\sigma}\psi_\rho\Pi_{\rho+\sigma}}{\tr\lr{\psi_\rho\rho}}+\frac{(1-c_r)\Pi_{\rho+\sigma}\psi_\sigma\Pi_{\rho+\sigma}}{\tr\lr{\psi_\sigma\rho}}\right\|_{\infty}^{-1}\nonumber\\
			&\stackrel{(a)}{=} \max_{1-\epsilon\leq c_r<1, \psi_\rho\in\cs(\I-\Pi_\sigma), \psi_\sigma\in\cs(\I)} \nonumber \\
			&\qquad \quad \left\|\frac{c_r\Pi_{\rho+\sigma}\psi_\rho\Pi_{\rho+\sigma}}{\tr\lr{\Pi_{\rho+\sigma}\psi_\rho\Pi_{\rho+\sigma}\rho}}+\frac{(1-c_r)\Pi_{\rho+\sigma}\psi_\sigma\Pi_{\rho+\sigma}}{\tr\lr{\Pi_{\rho+\sigma}\psi_\sigma\Pi_{\rho+\sigma}\rho}}\right\|_{\infty}^{-1}\nonumber\\
			&\stackrel{(b)}{\leq} \!\!\!\! \max_{\substack{ \tilde\psi_\rho\in\cs(\Pi_{\rho+\sigma}-\Pi_\sigma),\\1-\epsilon\leq c_r<1, \tilde \psi_\sigma\in\cs(\Pi_{\rho+\sigma})}} \left\|\frac{c_r\tilde \psi_\rho}{\tr\lr{\tilde\psi_\rho\rho}}+\frac{(1-c_r)\tilde\psi_\sigma}{\tr\lr{\tilde\psi_\sigma\rho}}\right\|_{\infty}^{-1}, \label{eq: ara1leq}	
		\end{align}
		where $(a)$ is obtained on writing $\rho=\Pi_{\rho+\sigma}\rho\Pi_{\rho+\sigma}$ and using cyclic property of trace operator. $(b)$ is obtained on writing $\Pi_{\rho+\sigma}\psi_\rho\Pi_{\rho+\sigma}$ as $\tilde \psi_\rho$ and $\Pi_{\rho+\sigma}\psi_\sigma\Pi_{\rho+\sigma}$ as $\tilde \psi_\sigma$, and observing that $\tilde\psi_\rho\in \mathcal{S}(\Pi_{\rho+\sigma}-\Pi_\sigma)$ and $\tilde\psi_\sigma\in \mathcal{S}(\Pi_{\rho+\sigma})$ and maximizing over the set $\tilde\psi_\rho\in \mathcal{S}(\Pi_{\rho+\sigma}-\Pi_\sigma)$ and $\tilde\psi_\sigma\in \mathcal{S}(\Pi_{\rho+\sigma})$. Now, combining \eqref{eq: ara1geq} and \eqref{eq: ara1leq}, we obtain $A_\rho^{a,1}$
	\begin{align}
		&=\!\!\!\!\!\!\!\!\max_{\substack{1-\epsilon\leq c_r<1, \psi_\sigma\in\cs(\Pi_{\rho+\sigma})\\ \psi_\rho\in\cs(\Pi_{\rho+\sigma}-\Pi_\sigma)}}\left\|\frac{c_r\psi_\rho}{\tr\lr{\psi_\rho\rho}}+\frac{(1-c_r)\psi_\sigma}{\tr\lr{\psi_\sigma\rho}}\right\|_{\infty}^{-1}. \label{eq: ara1fnl}
	\end{align}
	Let us call $\ds\psi=\frac{c_r\psi_\rho}{\tr\lr{\psi_\rho\rho}}+\frac{(1-c_r)\psi_\sigma}{\tr\lr{\psi_\sigma\rho}}$. Note that $\tr\lr{\psi\rho}=1$. Now, 		$\psi\leq\|\psi\|_{\infty}\I\Rightarrow \|\psi\|_{\infty}\rho-\rho^{1/2}\psi\rho^{1/2}\geq0\Rightarrow \|\psi\|_{\infty}\tr\lr{\rho}-\tr\lr{\psi\rho}\geq0\Rightarrow \|\psi\|_{\infty}\geq1$
	and so we get $A_\rho^{a,1} = \|\psi\|_{\infty}^{-1}\leq 1$. Further note that $\ds \psi\geq \frac{c_r\psi_\rho}{\tr\lr{\psi_\rho\rho}}$ and hence $A_\rho^{a,1}=\|\psi\|_{\infty}^{-1}\leq c_r^{-1} \tr\lr{\psi_\rho\rho} \|\psi_\rho\|_{\infty}^{-1}\stackrel{(c)}{\leq}(1-\epsilon)^{-1} \tr\lr{\psi_\rho\rho} \|\psi_\rho\|_{\infty}^{-1}\stackrel{(d)}{\leq}\ds\frac{1-\tr\lr{\Pi_\sigma\rho}}{1-\epsilon}$. The last two inequalities (refereed as $(c)$ and $(d)$) can be obtained using the fact that $c_r\geq 1-\epsilon$ and from result in Lemma \ref{lem: oneAchievableMax} in Appendix \ref{sec: maxNormMinimization}. Thus
	\begin{align*}
		A_\rho^{a,1}\leq \begin{cases}
			1, &\text{if }\epsilon>\tr\lr{\Pi_\sigma\rho},\\
			\ds\frac{1-\tr\lr{\Pi_\sigma\rho}}{1-\epsilon}, &\text{otherwise}.
		\end{cases}
	\end{align*}
	In first case, the equality is achieved by taking $\psi_\rho=\Pi_{\rho+\sigma}-\Pi_\sigma$ and $\psi_\sigma=\Pi_\sigma$, $c_r=1-\tr\lr{\Pi_\sigma\rho}$. In second case, observe that the maximum is achieved on taking $c_r=1-\epsilon$, $\psi_\rho=\Pi_{\rho+\sigma}-\Pi_\sigma$ and $\psi_\sigma=\Pi_\sigma$. Thus, in both the cases, the maximum is achievable.
	
	For the second set $\mathcal{E}_a^2(\rho,\sigma)$, maximizing $A_\rho(\Lambda)$ over the set $\mathcal{E}_a^2(\rho,\sigma)$ as parameterized in Lemma \ref{lem: paraAsymNeq2} and following similar steps, we get $
	A_\rho^{a,2}\isdefinedas\max_{\Lambda\in\mathcal{E}_a^2(\rho,\sigma)} A_\rho(\Lambda)$
	\begin{gather*}
		=\max_{\substack{ 0< c_s<1, \psi_\rho\in\mathcal{P}(\Pi_{\rho+\sigma}-\Pi_\sigma),\\ \psi_\sigma\in\mathcal{P}(\Pi_{\rho+\sigma}-\Pi_\rho)}}\left\|\frac{\psi_\rho}{\tr\lr{\psi_\rho\rho}}+\frac{1-c_s}{c_s}\frac{\psi_\sigma}{\tr\lr{\psi_\sigma\sigma}}\right\|_{\infty}^{-1},\\
		\leq \max_{\psi_\rho\in\mathcal{P}(\Pi_{\rho+\sigma}-\Pi_\sigma)} \left\|\frac{\psi_\rho}{\tr\lr{\psi_\rho\rho}}\right\|_{\infty}^{-1}=1-\tr\lr{\Pi_\sigma\rho}.
	\end{gather*}
	The maximum in the last step is obtained using Lemma \ref{lem: oneAchievableMax} in Appendix \ref{sec: maxNormMinimization}. 
	Note that $A_\rho^{a,1}>A_\rho^{a,2}$. So, we obtain $A_\rho^{a}=A_\rho^{a,1}$. Thus we obtain the given result.
\end{proof}

\bibliographystyle{IEEEtran}
\bibliography{refs}

@article{bushell1973hilbert,
	title={Hilbert's metric and positive contraction mappings in a Banach space},
	author={Bushell, Peter J},
	journal={Archive for Rational Mechanics and Analysis},
	volume={52},
	pages={330--338},
	year={1973},
	publisher={Springer}
}

@article{helstrom1969quantum,
	title={Quantum detection and estimation theory},
	author={Helstrom, Carl W},
	journal={Journal of Statistical Physics},
	volume={1},
	number={2},
	pages={231--252},
	year={1969},
	publisher={Springer}
}

@article{holevo1972analogue,
	title={An analogue of statistical decision theory and noncommutative probability theory},
	author={Holevo, Alexander Semenovich},
	journal={Trudy Moskovskogo Matematicheskogo Obshchestva},
	volume={26},
	pages={133--149},
	year={1972},
	publisher={Moscow Mathematical Society}
}

@article{ivanovic1987differentiate,
	title={How to differentiate between non-orthogonal states},
	author={Ivanovic, Igor D},
	journal={Physics Letters A},
	volume={123},
	number={6},
	pages={257--259},
	year={1987},
	publisher={Elsevier}
}

@article{peres1988differentiate,
	title={How to differentiate between non-orthogonal states},
	author={Peres, Asher},
	journal={Physics Letters A},
	volume={128},
	number={1-2},
	pages={19},
	year={1988},
	publisher={Elsevier}
}

@article{chefles1998unambiguous,
	title={Unambiguous discrimination between linearly independent quantum states},
	author={Chefles, Anthony},
	journal={Physics Letters A},
	volume={239},
	number={6},
	pages={339--347},
	year={1998},
	publisher={Elsevier}
}

@article{chefles1998quantum,
	title={Quantum state separation, unambiguous discrimination and exact cloning},
	author={Chefles, Anthony and Barnett, Stephen M},
	journal={Journal of Physics A: Mathematical and General},
	volume={31},
	number={50},
	pages={10097},
	year={1998},
	publisher={IOP Publishing}
}

@book{nielsen2001quantum,
	title={Quantum computation and quantum information},
	author={Nielsen, Michael A and Chuang, Isaac L},
	volume={2},
	year={2001},
	publisher={Cambridge university press Cambridge}
}

@article{feng2004unambiguous,
	title={Unambiguous discrimination between mixed quantum states},
	author={Feng, Yuan and Duan, Runyao and Ying, Mingsheng},
	journal={Physical Review A—Atomic, Molecular, and Optical Physics},
	volume={70},
	number={1},
	pages={012308},
	year={2004},
	publisher={APS}
}

@incollection{ogawa2005strong,
	title={{Strong converse and Stein's lemma in quantum hypothesis testing}},
	author={Ogawa, Tomohiro and Nagaoka, Hiroshi},
	booktitle={Asymptotic Theory of Quantum Statistical Inference: Selected Papers},
	pages={28--42},
	year={2005},
	publisher={World Scientific}
}

@article{datta2009min,
	title={Min-and max-relative entropies and a new entanglement monotone},
	author={Datta, Nilanjana},
	journal={IEEE Transactions on Information Theory},
	volume={55},
	number={6},
	pages={2816--2826},
	year={2009},
	publisher={IEEE}
}

@article{nussbaum2009chernoff,
	title={{The Chernoff lower bound for symmetric quantum hypothesis testing}},
	author={Nussbaum, Michael and Szko{\l}a, Arleta},
	journal={The Annals of Statistics},
	volume={37},
	number={2},
	pages={1040--1057},
	year={2009},
	publisher={Institute of Mathematical Statistics}
}

@article{barnett2009quantum,
	title={Quantum state discrimination},
	author={Barnett, Stephen M and Croke, Sarah},
	journal={Advances in Optics and Photonics},
	volume={1},
	number={2},
	pages={238--278},
	year={2009},
	publisher={Optica Publishing Group}
}

@article{datta2013smooth,
	title={A smooth entropy approach to quantum hypothesis testing and the classical capacity of quantum channels},
	author={Datta, Nilanjana and Mosonyi, Milan and Hsieh, Min-Hsiu and Brandao, Fernando GSL},
	journal={IEEE transactions on information theory},
	volume={59},
	number={12},
	pages={8014--8026},
	year={2013},
	publisher={IEEE}
}

@book{wilde2013quantum,
	title={Quantum information theory},
	author={Wilde, Mark M},
	year={2013},
	publisher={Cambridge university press}
}

@article{bae2015quantum,
	title={Quantum state discrimination and its applications},
	author={Bae, Joonwoo and Kwek, Leong-Chuan},
	journal={Journal of Physics A: Mathematical and Theoretical},
	volume={48},
	number={8},
	pages={083001},
	year={2015},
	publisher={IOP Publishing}
}

@book{hayashi2016quantum,
	title={Quantum information theory},
	author={Hayashi, Masahito},
	year={2016},
	publisher={Springer}
}

@book{watrous2018theory,
	title={The theory of quantum information},
	author={Watrous, John},
	year={2018},
	publisher={Cambridge university press}
}

@article{regula2022postselected,
	title={Postselected quantum hypothesis testing},
	author={Regula, Bartosz and Lami, Ludovico and Wilde, Mark M},
	journal={arXiv preprint arXiv:2209.10550},
	year={2022}
}

@inproceedings{gupta2023characterizing,
	title={Characterizing Acceptance in Post-Selection One-Shot Quantum Hypothesis Testing},
	author={Gupta, Saurabh Kumar and Gupta, Abhishek K},
	booktitle={Proc. IEEE International Symposium on Information Theory (ISIT)},
	pages={210--215},
	year={2023},
}

@article{ji2023postselected,
	title={Postselected communication over quantum channels},
	author={Ji, Kaiyuan and Regula, Bartosz and Wilde, Mark M},
	journal={arXiv preprint arXiv:2308.02583},
	year={2023}
}

@article{chefles1998strategies,
	title={Strategies for discriminating between non-orthogonal quantum states},
	author={Chefles, Anthony and Barnett, Stephen M},
	journal={Journal of Modern Optics},
	volume={45},
	number={6},
	pages={1295--1302},
	year={1998},
	publisher={Taylor \& Francis}
}

@article{fiuravsek2003optimal,
	title={Optimal discrimination of mixed quantum states involving inconclusive results},
	author={Fiur{\'a}{\v{s}}ek, Jarom{\'\i}r and Je{\v{z}}ek, Miroslav},
	journal={Physical Review A},
	volume={67},
	number={1},
	pages={012321},
	year={2003},
	publisher={APS}
}

@article{rudolph2003unambiguous,
	title={Unambiguous discrimination of mixed states},
	author={Rudolph, Terry and Spekkens, Robert W and Turner, Peter S},
	journal={Physical Review A},
	volume={68},
	number={1},
	pages={010301},
	year={2003},
	publisher={APS}
}

@inproceedings{stojnic2007unambiguous,
	title={Unambiguous discrimination between two rank-2 mixed quantum states},
	author={Stojnic, Mihailo and Hassibi, Babak},
	booktitle={Proc. IEEE International Symposium on Information Theory},
	pages={261--265},
	year={2007},
}

@article{croke2006maximum,
	title={Maximum confidence quantum measurements},
	author={Croke, Sarah and Andersson, Erika and Barnett, Stephen M and Gilson, Claire R and Jeffers, John},
	journal={Physical review letters},
	volume={96},
	number={7},
	pages={070401},
	year={2006},
	publisher={APS}
}

@article{herzog2009discrimination,
	title={Discrimination of two mixed quantum states with maximum confidence and minimum probability of inconclusive results},
	author={Herzog, Ulrike},
	journal={Physical Review A},
	volume={79},
	number={3},
	pages={032323},
	year={2009},
	publisher={APS}
}

@article{bagan2012optimal,
	title={Optimal discrimination of quantum states with a fixed rate of inconclusive outcomes},
	author={Bagan, E and Mu{\~n}oz-Tapia, Ramon and Olivares-Renter{\'\i}a, GA and Bergou, JA},
	journal={Physical Review A},
	volume={86},
	number={4},
	pages={040303},
	year={2012},
	publisher={APS}
}

@article{zhuang2020ultimate,
	title={Ultimate limits of approximate unambiguous discrimination},
	author={Zhuang, Quntao},
	journal={Physical Review Research},
	volume={2},
	number={4},
	pages={043276},
	year={2020},
	publisher={APS}
}

@article{gupta2024error,
	title={Error-Minimizing Measurements in Postselected One-Shot Symmetric Quantum State Discrimination and Acceptance as a Performance Metric},
	author={Gupta, Saurabh Kumar and Gupta, Abhishek K},
	journal={arXiv preprint arXiv:2409.13379},
	year={2024}
}

\end{document}